\documentclass[fleqn,usenatbib]{mnras}

\usepackage{newtxtext,newtxmath}

\usepackage[T1]{fontenc}

\DeclareRobustCommand{\VAN}[3]{#2}
\let\VANthebibliography\thebibliography
\def\thebibliography{\DeclareRobustCommand{\VAN}[3]{##3}\VANthebibliography}

\usepackage{graphicx}	
\usepackage{amsmath}	
\usepackage{orcidlink}  

\title[SN and AGN Feedback in Gas-Rich Mergers]{Supernova and AGN Feedback in Gas-Rich Galaxy Mergers at Cosmic Noon}

\author[W. Groger \& R. Teyssier]{
William Groger,$^{1}$\orcidlink{0009-0009-0500-4514}\thanks{E-mail: wg8165@princeton.edu (WG)}
and Romain Teyssier$^{1}$\orcidlink{0000-0001-7689-0933}
\\
$^{1}$Department of Astrophysical Sciences, Princeton University, 4 Ivy Lane, Princeton, NJ 08540, USA
}

\date{Accepted XXX. Received YYY; in original form ZZZ}

\pubyear{\the\year{}}

\begin{document}
\label{firstpage}
\pagerange{\pageref{firstpage}--\pageref{lastpage}}
\maketitle

\begin{abstract}
We present a suite of simulations of idealized mergers of two gas-rich, Milky Way-mass galaxies at cosmic noon using the adaptive mesh refinement code \textsc{ramses}. Our suite employs four feedback prescriptions: supernovae (SN) only, Active Galactic Nuclei (AGN) only, and two combined models with varying SN energy, allowing us to identify the role of each mechanism in regulating galactic properties. In these gas-rich environments, we find the role of AGN feedback to be subdominant. The post-merger stellar mass is set almost exclusively by SN feedback, differing by only 1~per~cent with and without AGN, despite the AGN injecting energy comparable to that of SN. Although most stars form in an initial burst before the galaxies interact, isolated control simulations show that the merger dominates star formation from just before the first pericentric passage onwards. Over this period, the stellar mass formed is 6 per cent higher with AGN than without, while doubling the SN energy reduces it by 60 per cent. Our explicitly resolved multiphase gas, spanning $10^2-10^9 \, \rm K$, enables a self-regulating accretion cycle in which cold gas is funnelled to the galactic centre during pericentric passages, driving AGN activity that in turn heats and disperses the surrounding gas, suppressing further accretion. All simulations quench during the final inspiral. A post-starburst phase lasting $50-150$ Myr follows the first pericentric passage, consistent with observed E+A galaxies. These results suggest that in gas-rich environments at cosmic noon, SN feedback is the primary regulator of stellar mass during major mergers.

\end{abstract}

\begin{keywords}
methods: numerical -- galaxies: interactions -- galaxies: supermassive black holes -- galaxies: active -- galaxies: ISM -- galaxies: starburst
\end{keywords}



\section{Introduction}
In the standard hierarchical picture \citep{White1978MNRAS}, galaxies grow via mergers with dark matter haloes pulling stars and gas into increasingly massive systems. Major mergers of gas-rich galaxies funnel gas towards their centres. This drives intense episodes of both star formation and growth of the supermassive black holes (SMBHs) in galactic nuclei, fundamentally reshaping their hosts. The connection between mergers, star formation, and quasar activity is particularly important at cosmic noon ($z \sim 2$--$3$), when cosmic star formation rate and quasar activity both peaked \citep{Madau2014ARA&A, Hopkins2007ApJ} and galaxies were significantly more gas-rich than local counterparts. The coalescence of SMBH binaries during these mergers produces low-frequency gravitational waves, a primary focus of the upcoming LISA mission \citep{Amaro-Seoane2017arXiv}, motivating a detailed understanding of dual-AGN activity and the gaseous environments accompanying galaxy mergers.

SMBHs appear in the centres of almost all massive galaxies, and their masses correlate tightly with host galaxy properties such as bulge mass and stellar velocity dispersion \citep{Kormendy2013ARA&A}, strongly implying a co-evolutionary relationship. The energy released by accretion onto SMBHs is widely invoked to self-regulate SMBH growth and control star formation. AGN feedback is thought to operate in two distinct modes with radiative winds active at high accretion rates and kinetic jets at low accretion rates \citep{Churazov2005MNRAS, Merloni2008MNRAS}. This effect is of particular importance during mergers when gas inflows fuel both processes. SN from massive stars inject energy and momentum into the ISM, drive turbulence, launch outflows, and regulate the gas supply available for star formation. The relative importance of feedback from AGN and SN is currently uncertain in gas-rich, high-redshift systems where both mechanisms are expected to play significant roles. Understanding the interplay between the two is crucial for interpreting observations of distant galaxies and for constructing accurate models of galaxy evolution. 

Idealized numerical simulations have played a central role in studying the connections between mergers, star formation, and black hole growth. The first numerical models of galaxy interactions \citep{Toomre1972ApJ} showed that tidal torques can funnel material towards galactic centres, providing an early indication that mergers may lead to starbursts. Later work that included gas and black hole physics found that these inflows fuel both star formation and SMBH growth, with AGN feedback both expelling gas and quenching star formation \citep{Springel2005MNRAS, DiMatteo2005Natur, Hopkins2006ApJS}. These studies, however, employed an effective equation of state to model the ISM, suppressing its multiphase nature. More recent studies have shown that explicitly resolving the multiphase ISM changes the coupling between feedback and galactic properties \citep{Hopkins2013MNRAS, Moreno2021MNRAS, Sivasankaran2026MNRAS}. Additionally, recent work utilizing effective equation-of-state models has studied the role of AGN jet feedback during major mergers of gas-rich galaxies \citep{Talbot2024MNRAS}. At higher redshift, cosmological zoom-in simulations of galaxies at Cosmic Dawn ($z \gtrsim 9$) have shown that in a turbulent, multiphase ISM, accretion is stochastic, cycling between ``feast'' and ``starvation'' modes \citep{Sunseri2026MNRAS}. While these simulations probe the earliest stages of AGN growth, the same stochastic accretion behaviour may extend to the gas-rich mergers of cosmic noon explored in this work.

In this paper, we present idealized major merger simulations of two gas-rich, Milky Way-mass galaxies at cosmic noon. Our simulations are designed to characterize the effects of SN and AGN feedback in regulating star formation, BH growth, and the multiphase structure of the ISM. We employ simulations with SN-only, AGN-only, and two combined models with different SN energies, allowing us to study the interplay between and isolated effects of the two feedback mechanisms. The paper is organized as follows. In Section \ref{sec:methods} we describe the simulation setup, initial conditions, and feedback prescriptions. In Section \ref{sec:results} we present our results on the merger dynamics, stellar and BH mass evolution, and the phase structure of the ISM. In Section \ref{sec:discussion} we compare our findings with previous papers and discuss observational implications. Lastly, in Section \ref{sec:conclusions} we summarize our findings and present possible future work.

\section{Methods} \label{sec:methods}
In this paper, we use the adaptive mesh refinement (AMR) code, \textsc{ramses} \citep{Teyssier2002A&A} (via its newest implementation provisionally called \textsc{mini-ramses}) to simulate the interactions of baryonic gas, star clusters, sink particles (BHs), and dark matter. We discuss the interactions of two Milky Way-sized gas-rich galaxies embedded in dark matter haloes with initial conditions adapted from the \textit{AGORA} project \citep{Kim2016ApJ}. 

\subsection{\textsc{ramses}}

\textsc{ramses} evolves gas using an Eulerian approach on an adaptively-refined grid of cubical cells, while dark matter, star clusters, and sink particles are evolved using a Lagrangian approach. Gas is coupled to particles (dark matter, stars, and sinks) by the Poisson equation. Star clusters form from and feed back into the gas via star formation and stellar feedback. Sinks are coupled to the gas by AGN feedback, which consists of two modes. In the quasar mode, when accretion is above a threshold fraction of the Eddington limit, energy is deposited isotropically, while in the jet mode, energy and momentum are injected anisotropically along the sink's angular momentum axis.

\subsection{Initial Conditions}\label{subsec:ic}
We initialize a 1 Mpc cube with periodic boundary conditions. We set the minimum refinement level to  $l_{\rm min} = 7$ and the maximum level to $l_{\rm max} = 14$, corresponding to cell lengths of $7.8$ kpc at the coarsest level and $61$ pc at the finest level. Refinement is invoked by a Lagrangian mass threshold if a cell has gas mass greater than 8 times the initial cell mass at that level. We also ensure that all sinks are always refined to the maximum level.

Each galaxy is constructed from the AGORA isolated-disc initial conditions, with the gas disc mass increased to represent a gas-rich progenitor. Each galaxy is embedded in a dark matter halo with $M_{200}=10^{12} \,M_\odot$ and concentration c = 10, sampled with $10^6$ particles of mass $1.3\times 10^6 \,M_\odot$. Each galaxy contains a stellar disc of $3.9\times10^{10} \,M_\odot$ with scale length 3.4 kpc and a Hernquist bulge of $4.3\times10^{9} \,M_\odot$ with scale radius 0.34 kpc. These populations are sampled with $10^6$ and $10^5$ particles with mass $3.9\times10^4 \,M_\odot$ and $4.3\times10^4 \,M_\odot$, respectively. The gas disc has mass $2.9\times 10^{10}\,M_\odot$ (3.3× the AGORA value), and an initial temperature of $T/\mu = 10^4\,{\rm K}$. All gas, including the ambient medium, is initialized at solar metallicity. This is appropriate for massive star-forming galaxies at $z\sim 2$ whose gas-phase metallicities lie only $\sim0.15$-$0.3$ dex below local galaxies of the same stellar mass \citep{Sanders2015ApJ}. As we do not analyse chemical enrichment, metallicity only affects our results through gas cooling. The discs have an exponential surface density profile with a scale length of 2.6 kpc and a vertical scale height of 0.26 kpc, truncated at 20 kpc radially and 2.6 kpc vertically. The initial gas fraction,$M_{\rm gas}/ (M_{\rm gas}+ M_{\star}) = 40$~per~cent.

The galaxies are both placed in the $x-y$ plane with spin axes aligned with $\hat z$ and an initial separation of 325 kpc. Black holes of mass $1.3\times 10^7 M_\odot$ are placed at the centres of these galaxies.
The galaxies and black holes are given initial velocities such that the galaxies are on a parabolic orbit with an expected pericentric separation of 2 kpc. The initial separation and pericentric distance are chosen to match \citet{Talbot2024MNRAS}. The remainder of the box is filled with a uniform, low-density ambient medium with $n_H = 10^{-6} \rm cm^{-3}$ and $T/\mu = 10^6 \rm K$. We run all of our simulations until the two galaxies settle into a stable configuration, $\gtrsim 2.5$ Gyr. Simulation outputs are written every 48.9 Myr, and quantities derived from differences between outputs, such as the BH feedback power, are averaged over this interval.

To separate merger-driven effects from secular evolution, we also evolve a single galaxy in isolation for each of the four feedback models in Table \ref{tab:simulations}. These isolated runs use the same initial conditions, physics and numerical parameters as the merger simulations. The included galaxy is given no bulk velocity and placed at the centre of the box. Because each merger simulation contains two galaxies, we compare merger quantities with twice the corresponding isolated quantity.

We model gas cooling using \textsc{ramses}'s cooling module \citep{Teyssier2002A&A}.
Cooling rates are computed from a grid spanning $10^{-10} <n_H/{\rm cm^{-3}}<10^{6}$ and temperatures $10^{-2}< T/{\rm K} < 10^{9}$. These values are then interpolated using cubic Hermite splines. Metal cooling is performed using Cloudy tables at solar metallicity \citep{Ferland1998PASP} rescaled to the local gas metallicity. Photoionization heating from a uniform ultraviolet background is included using the Courty model \citep{Courty2004A&A}.

Star formation is simulated by converting gas into stars at a rate proportional to the local free-fall time. Leaf cells can undergo star formation if their gas exceeds $n_\star = 10\,\mathrm{cm^{-3}}$. The mass of gas converted to stars in a timestep is given by:
\begin{equation}
    \Delta m_\star = \epsilon_{\star} \frac{\Delta t}{t_{\rm ff}} m_{\rm cell},
\end{equation}
where $t_{\rm ff} = \sqrt{3\pi/32G\rho_{\rm gas}}$ is the local free-fall time, $\Delta t$ is the timestep, $m_{\rm cell}$ is the gas mass in the cell, and $\epsilon_\star = 0.1$ is a constant efficiency parameter. This results in a star formation rate density $\dot{\rho}_\star \propto \rho_{\rm gas}^{3/2}$, equivalent to a Schmidt law with exponent $3/2$ \citep{Schmidt1ApJ1959, KennicuttARA&A1998}. Stars are created stochastically by Poisson sampling the expected stellar mass formed in each timestep \citep{RaseraA&A2006, Teyssier2002A&A}. Star particles have mass $m_\star = 1.2\times10^4 \,M_{\odot}$ and are given the position, velocity, and metallicity of their parent cells. Formation times are chosen from a random uniform distribution within the timestep. Gas cells lose $\Delta m_\star$ to conserve mass. This mass removal is limited to 90~per~cent of the cell mass to avoid numerical issues. The gas pressure is also updated following the removal to preserve the local gas temperature. 

We do not allow our BH particles to merge. Our simulations do not include a subgrid model to resolve hardening of the BH binary below the resolution scale, as is done in \cite{Li2025A&A}. We also do not allow sinks to form other than the two SMBHs from our initial conditions. Accretion of gas onto sink particles is modelled using a Bondi-Hoyle-Lyttleton (BHL) scheme \citep{HoyleLyttleton1939,BondiHoyleMNRAS1944,BondiMNRAS1952}. Star particles are not accreted. Gas properties are estimated by averaging over a kernel-weighted accretion region using a Piecewise Cubic Spline (PCS) \citep{HockneyEastwood1981} interpolation scheme centred on the sink particle. The accretion rate is given by:
\begin{equation}
    \dot M_{\rm BHL} = 4 \pi \lambda_c\rho_{\infty}v_B r_B^2
\end{equation}
where $\lambda_c = e^{3/2}/4$ is the sonic point parameter \citep{KrumholzAPJ2004}, $\rho_\infty$ is the gas density extrapolated to infinite distance, $v_B = \sqrt{c_s^2 + v_{\rm rel}^2}$ is the effective Bondi velocity, where $c_s$ is the kernel averaged sound speed and $ v_{\rm rel}$ is the relative velocity of gas between the sink and the surrounding gas, and $r_B = GM_{BH}/v_B^2$ is the Bondi radius. $\rho_\infty$ is extrapolated from $\rho_{gas}$ using the analytic critical Bondi density profile \citep{KrumholzAPJ2004} where $\alpha \equiv \rho/\rho_{\infty}$ is computed as a function of $r/r_B$. Mass is removed from the cells in the kernel in proportion to both their PCS weights and local gas density. We further limit our accretion to not exceed the Eddington limit using $\dot M_{\rm BH}={\rm min}(\dot M_{\rm BHL}, \dot M_{\rm Edd})$. We additionally ensure that no more than 75~per~cent of the kernel-averaged gas mass is accreted in a given timestep \citep{BeckmannMNRAS2018}.

\begin{table*}
\centering
\caption{Feedback prescriptions for simulations in our suite.}
\begin{tabular}{|c|c|c|c|}
\hline
Simulation & Supernova Feedback & AGN Feedback & SN Energy (erg) \\
\hline
AGN & No & Yes & -- \\
SN & Yes & No & $2\times10^{51}$ \\
SN + AGN & Yes & Yes & $2\times10^{51}$ \\
Strong SN + AGN & Yes & Yes & $4\times10^{51}$ \\
\hline
\end{tabular}
\label{tab:simulations}
\end{table*}

To test the impact of different feedback mechanisms on the evolution of galactic properties, we run a suite of four simulations comparing the effects of AGN feedback alone, SN feedback alone, and both in combination. In all of our simulations with SN ("SN", "SN + AGN", and "Strong SN + AGN"), we adopt a mass-normalized supernova rate of $\eta_{\rm SN}=0.2$ (2 supernovae per $100 M_\odot$). SN feedback is implemented using a mechanical feedback scheme in which mass and momentum are injected into the surrounding gas following the prescription of \cite{Kimm2015MNRAS}. In "SN" and "SN + AGN" we adopt $E_{\rm SN}=2\times10^{51}$ ergs per SN and in "Strong SN + AGN" we adopt $E_{\rm SN}=4 \times10^{51}$ ergs per SN. Our fiducial choice corresponds to $4\times10^{49}$ erg per solar mass of stars formed. This is the same SN energy per unit stellar mass employed in the SPHINX simulations \citep{Rosdahl2018MNRAS}, which use the same feedback scheme and were calibrated to roughly reproduce the high-redshift stellar mass-halo mass relation. Such boosts are commonly invoked to compensate for numerical overcooling at finite resolution and for early feedback processes not modelled explicitly.

Because our simulations are not embedded within a cosmological volume, the galaxies do not experience the cosmological gas accretion that sustains star formation in galaxies at cosmic noon (following the \cite{Dekel2009Natur} model $\sim 80 \, M_\odot \rm yr^{-1}$ of baryonic inflow for haloes of this mass at $z\approx 2$). We therefore initialize the discs with a high gas fraction and adopt SN parameters such that the star formation rate averaged over the first 200 Myr ($\sim70\,M_\odot\,{\rm yr}^{-1}$ per galaxy in "SN" and "SN + AGN" and $\sim60\,M_\odot\,{\rm yr}^{-1}$ in "Strong SN + AGN") is consistent with the $z\sim 2$ star-forming main sequence for galaxies of this stellar mass ($\sim80\,M_\odot\,{\rm yr}^{-1}$; \cite{Speagle2014ApJS}). In the "AGN" simulation, where SN feedback is turned off, the average is $130 M_\odot \rm yr^{-1}$. Without gas replenishment, the star formation rate drops to a few $M_\odot \rm yr^{-1}$ before the galaxies interact.

In our simulations with AGN ("AGN", "SN + AGN", and "Strong SN + AGN"), our sinks transition from jet to quasar mode when accreting above 1~per~cent of the Eddington limit, following the transition observed in X-ray binaries \citep{Maccarone2003A&A} and applied to AGN feedback by \cite{Dubois2012MNRAS}. In the quasar mode, energy is injected thermally with efficiency $\eta_{\rm quasar} L$, where $L = \eta_{\rm rad} \dot M_{\rm BH} c^2$. In the jet mode, active when accretion is below 1~per~cent of the Eddington limit, momentum is injected anisotropically along the BH spin axis in a cone with opening angle $60^\circ$ and effective efficiency $ \eta_{\rm boost} L/c$. Here $\eta_{\rm rad} = 0.1$ is the radiative efficiency, $\eta_{\rm quasar} = 0.15$ is the quasar mode coupling efficiency, and $\eta_{\rm boost} = 10$ is the momentum boost factor. Feedback energy is deposited into a sphere with radius 4 cells (244 pc). Our simulation suite is summarized in Table \ref{tab:simulations}.

Throughout this paper, stellar masses refer to stars formed during the simulation, measured from the birth mass of each star particle, before SN mass return, and exclude the initial stellar disc and bulge unless stated otherwise. Gas temperatures are reported as $T/\mu = m_{\rm p}P/(\rho k_{\rm B})$.

\section{Results} \label{sec:results}
We present the results of our suite of simulations, comparing the effects of our different feedback prescriptions on the orbital dynamics, mass evolution of stars and BHs, and gas properties. We organize our discussion into three subsections: the overall dynamics and evolution of the system, the gas phase structure of the "SN+AGN" simulation, and a cross-simulation comparison of gas properties.

\subsection{Merger Dynamics and Feedback Evolution}
\label{subsec:dynamicsandfeedback}
\begin{figure}
    \centering
    \includegraphics[width=1.0\linewidth]{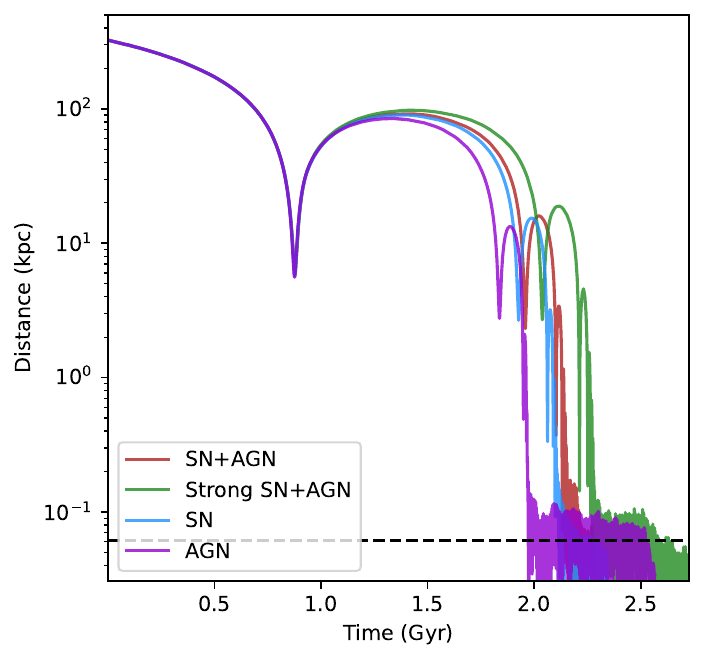}
    \caption{Distance between the BHs plotted vs time for different feedback prescriptions. The dashed black line represents the maximum resolution of our AMR grid.}
    \label{fig:inspiral}
\end{figure}

\begin{figure*}
    \centering
    \includegraphics[width=1.0\textwidth]{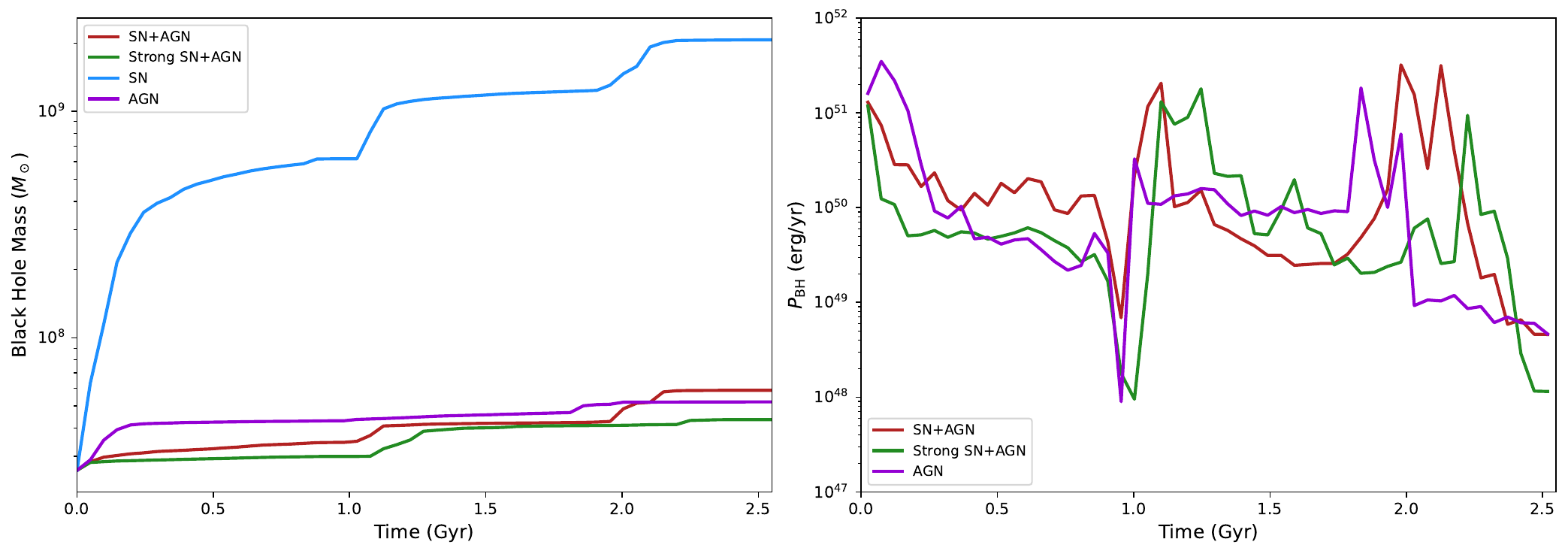}
    \caption{Total BH mass and energy injected by AGN into the surrounding environment. Feedback power is given by $\eta_{\rm feedback} L$ where $\eta_{\rm feedback}$ is the AGN feedback efficiency, and $\eta_{\rm rad}$ is the radiative efficiency.}
    \label{fig:bhevo}
\end{figure*}

\begin{figure*}
    \centering
    \includegraphics[width=1.0\textwidth]{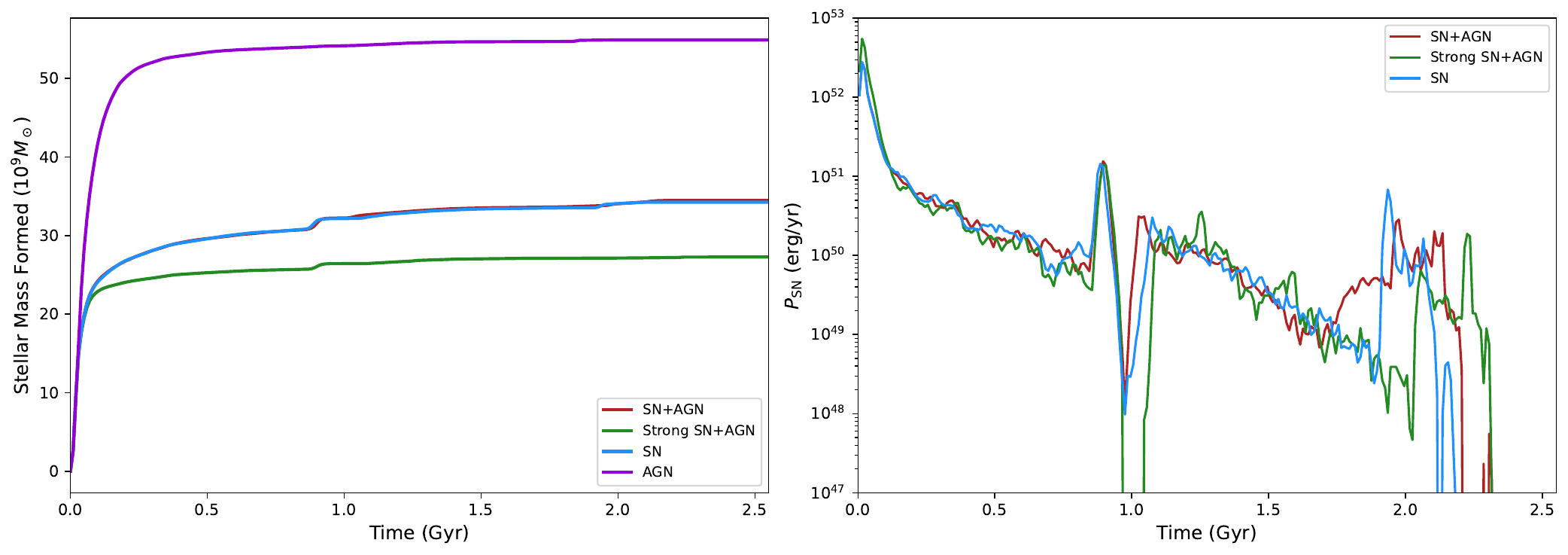}
    \caption{Total stellar mass formed and energy injected by SN into the surrounding environment. Feedback power is given by $E_{\rm SN} \eta_{\rm SN} \dot M_{\star}$, where $E_{\rm SN}$ is the energy produced by supernovae, $\eta_{\rm SN}$ is the mass normalized supernova rate, and $\dot M_{\star}$ is the star formation rate.}
    \label{fig:stellarevo}
\end{figure*}

In Fig. \ref{fig:inspiral} we show the distance between the two BHs as a function of time. The initial dynamics of the system appear remarkably similar, with minimal differences seen through the first pericentric passage. The simulations begin to diverge as the BHs near first apocentre. The "AGN" simulation reaches first apocentre both earliest in time and at the smallest separation between the two BHs. The "SN," "SN+AGN," and "Strong SN+AGN" runs reach first apocentre progressively later and at progressively larger separations. Subsequent apocentres maintain this distance hierarchy. Pericentric passages, however, do not exhibit the same clear trend, with separations at periapse showing no consistent ordering between the simulations. The speed of this phase of the inspiral is determined by dynamical friction effects. Due to the lack of SN, star formation is largely unregulated in the "AGN" simulation. This extra stellar mass results in stronger dynamical friction. By contrast, "Strong SN + AGN" has the least star formation, leading to comparatively weakened damping and a slower inspiral. In "SN + AGN" and "SN," where stellar mass is comparable, the larger BH masses of "SN" lead to a faster inspiral. This is a smaller effect than the difference in stellar masses. BH and stellar mass evolution are shown in the left panels of Fig. \ref{fig:bhevo} and Fig. \ref{fig:stellarevo}.

Despite having the fastest initial inspiral, the BHs in the "AGN" simulation continue to oscillate, with apocentric separation remaining above the simulation's maximum resolution for more than 500 Myr after pericentric separation first falls below this resolution. The remaining simulations complete this final stage of the inspiral more rapidly, with apocentric separation falling below the resolution limit a few hundred Myr after pericentric separation. We caution that this extended sub-resolution oscillation may result from an inability to resolve dynamical friction and stellar hardening below the resolution scale. Accordingly, the delayed inspiral should be interpreted as an upper bound rather than a true coalescence time.

\begin{figure*}
    \centering
    \includegraphics[width=1.0\textwidth]{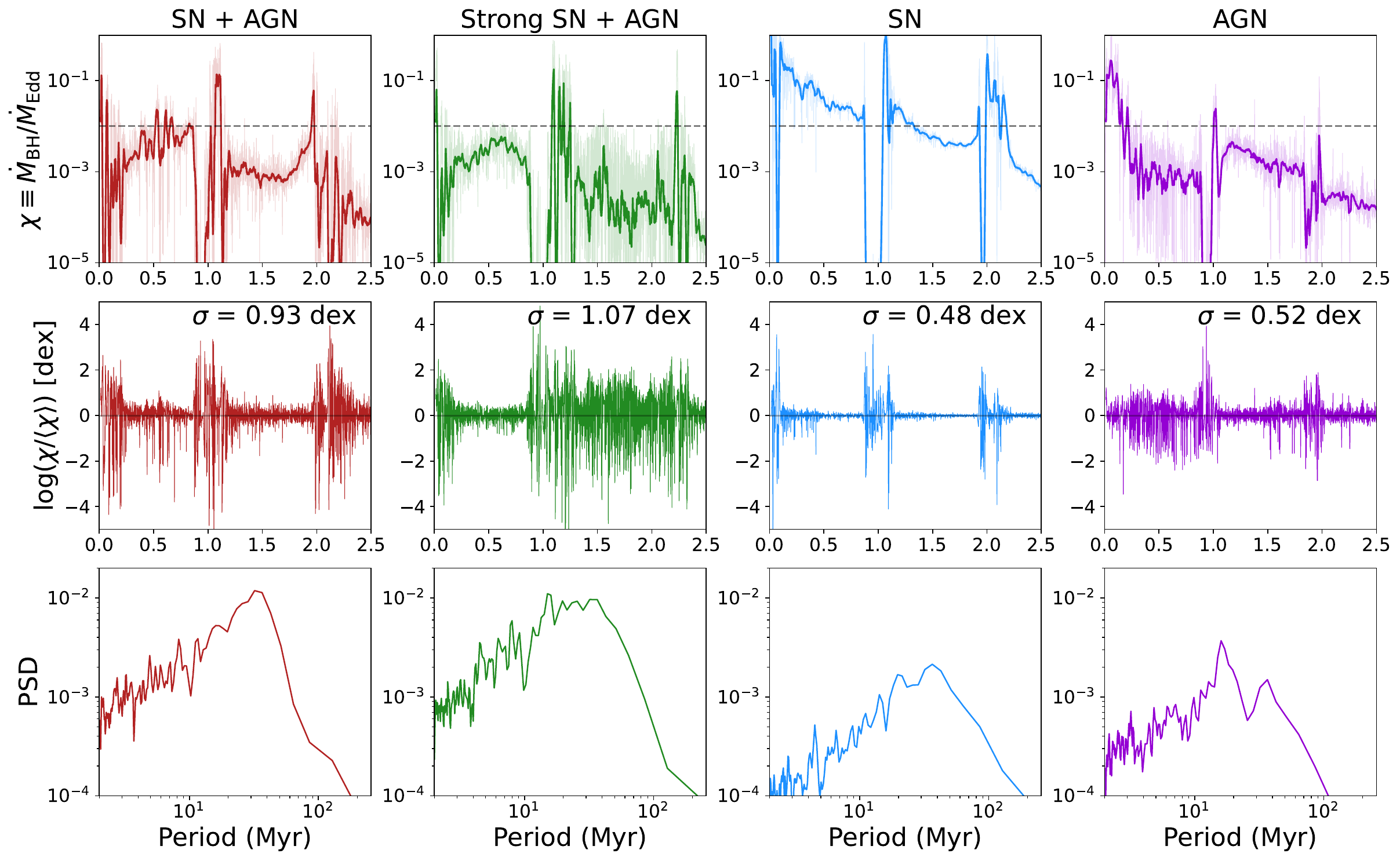}
    \caption{The top row plots the Eddington ratio $\chi \equiv \dot{M}_{\rm BH}/\dot{M}_{\rm Edd}$ with a 25 Myr rolling average (solid line) and the 1~per~cent Eddington threshold (dashed). The middle row plots logarithmic residuals $\log_{10}(\chi/\langle\chi\rangle)$ with standard deviation $\sigma$ indicated. The bottom row plots power spectral density computed by applying Welch's method using 256 bin segments and the Hann window function. All simulations exhibit a rising power-law slope $\alpha \approx 1$ at periods below the 25~Myr rolling window. Differences arise in the normalization of the power spectral density, which is set by $\sigma$.}
    \label{fig:eddington}
\end{figure*}

In Fig. \ref{fig:eddington} we show the accretion history of one BH from each of our suite of simulations as a fraction of the Eddington limit, $\chi = \dot M_{\rm BH}/\dot M_{\rm Edd}$. We overplot a 25 Myr rolling average of $\chi$. For all feedback prescriptions, the BH begins accreting at a significant fraction of its Eddington limit at the start of the simulation. This phase lasts significantly longer for simulations with only one of the two feedback modes active than for our simulations with both AGN and SN feedback. After the initial burst of accretion, the simulations with both feedback mechanisms accrete at $\sim$1~per~cent of the Eddington rate, the threshold separating jet and quasar modes. While the "SN + AGN" simulation spends much of this time above this threshold in the quasar mode, the "Strong SN + AGN" case is instead in the jet mode.

In all simulations, the BHs see a sudden decrease in accretion rate during the first pericentric passage of the system, followed by a rapid increase in accretion as the BHs begin to separate again. This decrease is associated with both an increase in temperature and a decrease in density of the gas around the BH. During the burst of accretion following pericentre,  all simulations except "AGN" see the BHs accrete near the Eddington limit before accretion slows as they each enter the jet mode until the second pericentric passage, where accretion again approaches the Eddington limit. Following this final burst, accretion slows significantly, falling several orders of magnitude sub-Eddington, as the BHs complete their inspiral and settle into quiescence.

Unlike the other simulations, the SN simulation maintains a relatively smooth accretion history, lacking the abrupt fluctuations of several orders of magnitude in Eddington fraction seen when AGN feedback is present. This variability appears to be set primarily by the temperature of the gas around the BH, which sees stronger fluctuations in simulations with AGN feedback. Although the presence of SN feedback results in larger variations in gas density near the BH over time, this does not appear to produce significant effects on the accretion history.

In the bottom two rows of Fig. \ref{fig:eddington}, we plot the time evolution of AGN variability. We compute logarithmic residuals $\log_{10}(\chi/\langle\chi\rangle)$, where $\langle\chi\rangle$ is the rolling average over our 25 Myr smoothing window. This allows us to identify short-timescale deviations from the overall accretion trend. We use the standard deviation of the residuals to quantify the strength of variability in our simulations. We find that $\sigma = 0.93$, 1.07, 0.48, and 0.52 dex for SN+AGN, Strong SN+AGN, SN-only, and AGN-only, respectively. SN+AGN has typical fluctuations 9 times stronger or weaker than the 25 Myr rolling average, computed as $10^{\sigma}$, exceeding the variability of our SN-only and AGN-only simulations individually, which have typical fluctuations of only a factor of $\sim$3 relative to the rolling average. Combining both feedback mechanisms produces a nonlinear effect on the accretion variability.

In the bottom row of Fig. \ref{fig:eddington} we identify relevant timescales by computing the power spectral density (PSD) of the residuals using Welch's method with 256-bin segments, 50~per~cent overlap, and a Hann window, following the methodology used by \cite{Andalman2025MNRAS} to study star formation variability. The PSD increases with period as ${\rm PSD} \propto \tau$, at periods $\tau$ below the 25 Myr window. We verified that this slope is insensitive to the length of the smoothing window, with the same power law identified using 10 Myr and 50 Myr windows. This $\omega^{-1}$ spectrum is much shallower than the $\omega^{-2}$ spectrum expected for supersonic turbulence. Several physical mechanisms may be responsible for the observed power law. The nonlinear dependence of the accretion rate on the local density $\dot M \propto\rho/c_s^3$ preferentially weights high-density post-shock gas structures, which may redistribute power from the $\omega^{-2}$ spectrum of Burgers turbulence to shallower slopes. Alternatively, supersonic turbulence produces shocks and filaments with a broad distribution of crossing timescales. The superposition of their contributions may also result in a shallower spectrum. Additionally, the Bondi sphere samples multiple independent turbulent cells, averaging their effect and suppressing high-frequency fluctuations.


\begin{figure*}
    \centering
    \includegraphics[width=1.0\textwidth]{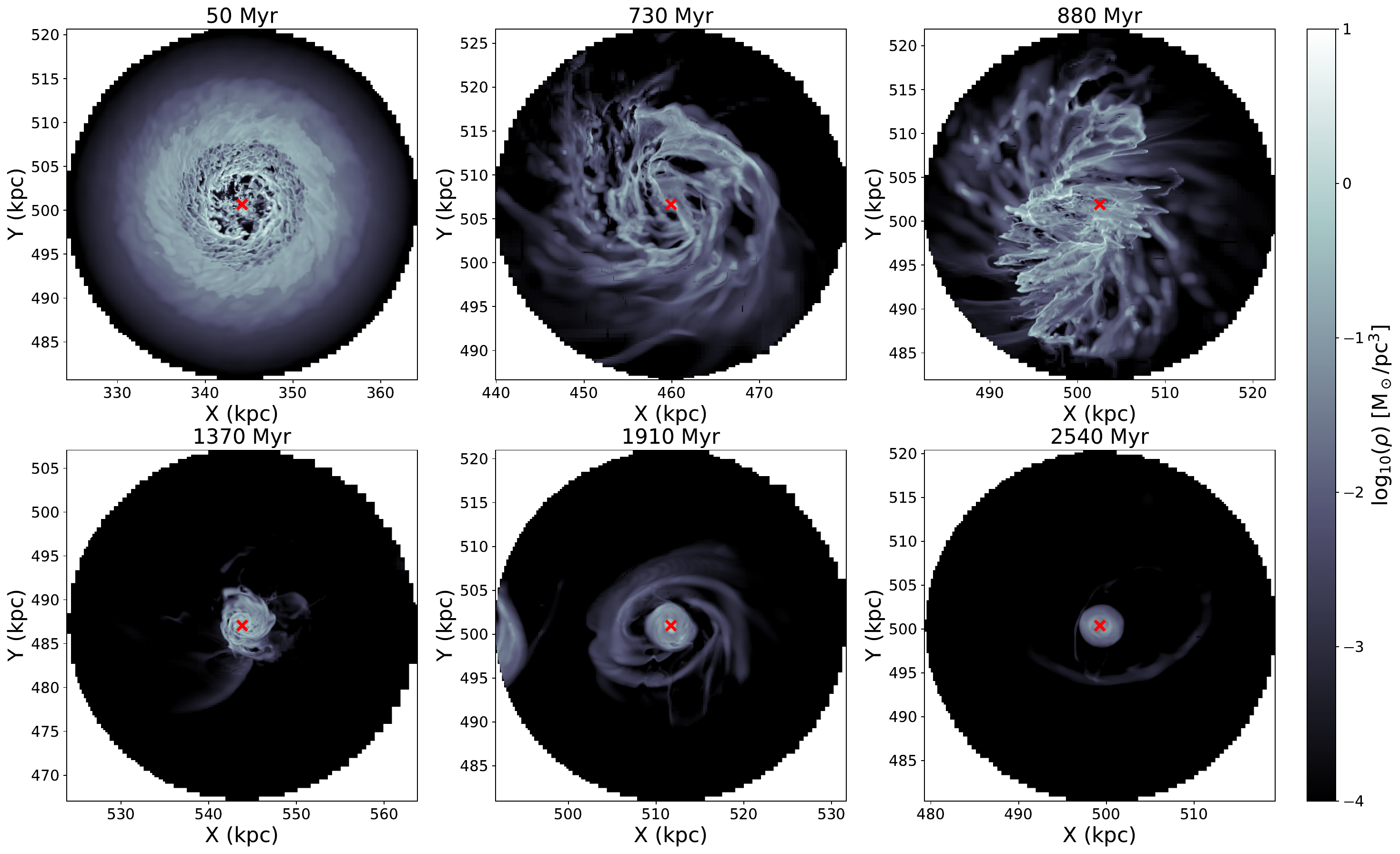}
    \caption{Snapshots of mass-weighted gas density, integrated along the line of sight, taken at selected times. All panels depict spheres centred at one of the BHs, indicated by a red x, with radius 20 kpc.}
    \label{fig:xygas}
\end{figure*}

In Fig. \ref{fig:xygas} we show the face-on mass-averaged gas density, integrated along the line of sight through a sphere with radius 20 kpc, at selected times for the "SN + AGN" simulation. The selected times show the gas disc after the initial burst of star formation (50 Myr), just before the first pericentric passage (730 Myr), at pericentric passage (880 Myr), at apocentre (1370 Myr), just before the second pericentric passage (1910 Myr), and at the end of our simulation (2540 Myr). 

In the initial disc, the high star formation rates and associated supernovae drive the formation of many underdense bubbles in the inner region. At 730 Myr, we see the formation of a radial gas inflow triggered by tidal interactions that appears to funnel gas towards the central BH. At this time, the gas disc has many large underdense regions and begins to show tidal distortion from the companion galaxy. These effects result in an asymmetric spiral structure. At pericentric passage, the gas density in the sphere remains high, but the galaxies have lost much of their coherent structure due to the strong tidal forces. When the galaxy reaches apocentre at 1370 Myr, the disc structure has reformed into a more compact configuration, extending only a few kiloparsecs radially, and spiral arms are clearly visible. Immediately before the second pericentric passage, the tidal effects from the companion galaxy again appear to modify the gas distribution of the galaxy. Although the central disc remains at only a few kiloparsecs, the spiral arms are tidally stretched, extending to roughly 10 kpc. A similar effect can be seen in one of the spiral arms of the companion, which extends into the spherical region. In the final state of the galaxy, all remaining gas condenses into a circumbinary disc. Although this disc is similar in radius to the disc seen at first apocentre, the remaining gas is orders of magnitude less dense and no spiral arms can be seen.

\begin{figure*}
    \centering
    \includegraphics[width=1.0\textwidth]{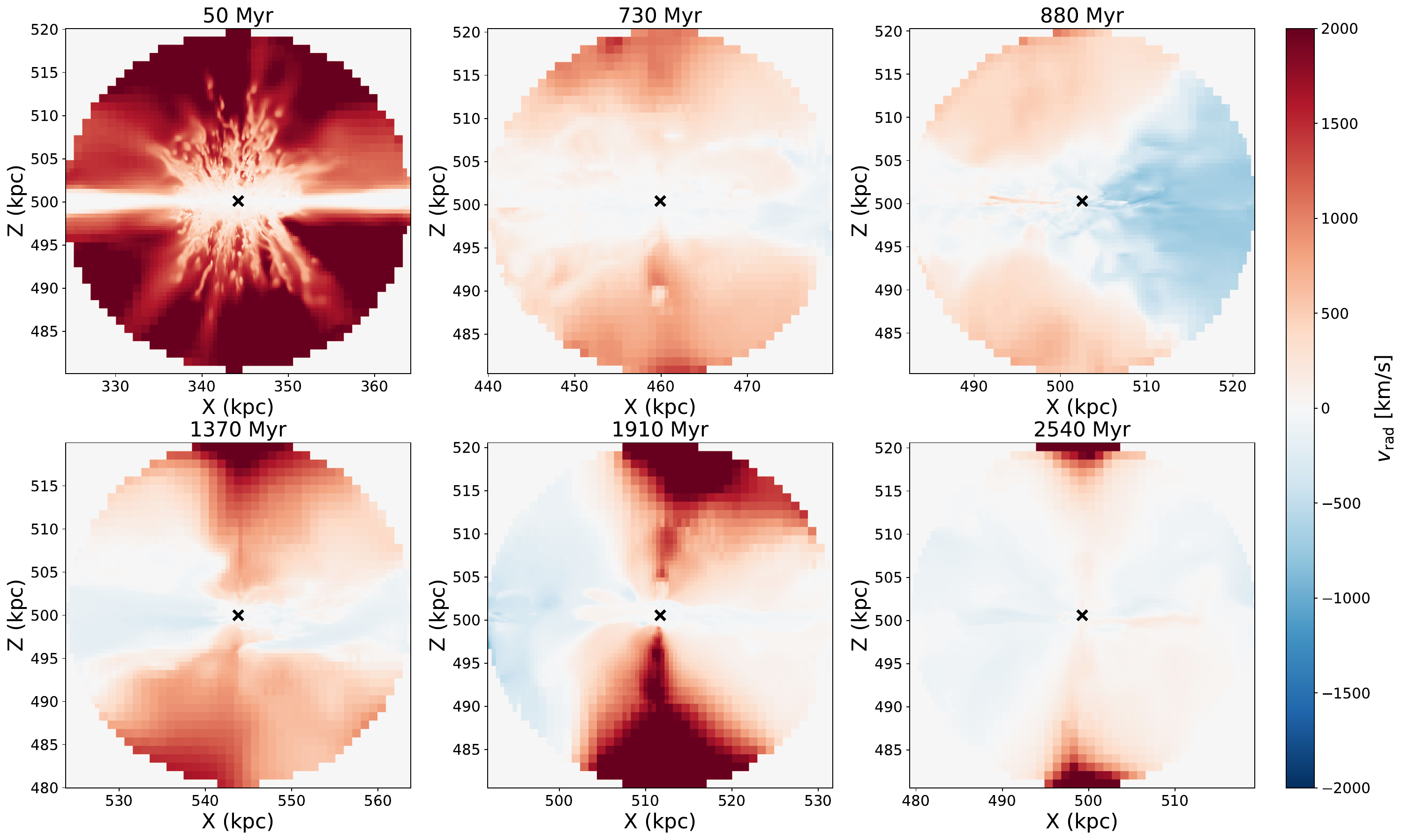}
    \caption{Snapshots of mass-weighted radial velocity, integrated along the line of sight, taken at selected times. All panels depict spherical regions centred at one of the BHs, indicated by a black x, with radius 20 kpc.}
    \label{fig:xzradial}
\end{figure*}

In Fig. \ref{fig:xzradial}, we show the edge-on mass-averaged radial velocity, integrated along the line of sight through a spherical region with radius 20 kpc, at selected times for the "SN + AGN" simulation. Radial velocities are measured relative to the position and velocity of the BH at the centre of each panel. The times shown are the same selected times from Fig. \ref{fig:xygas}. Initially, the galactic outflows are dominated by gas expelled from supernovae. As supernovae eject mass isotropically, the outflows cancel in projection, and no net radial velocity is observed within the disc plane. Outside of the disc, however, we observe strong outflows with speeds exceeding $\sim1000$ km/s. At both 730 Myr and 880 Myr, we do not observe strong outflows in the galaxy. At these times, the star formation rate has slowed drastically, resulting in significantly weaker outflows from supernovae. At 880 Myr, we observe, however, inflows of several hundred km/s on one side of the galaxy, associated with gas from the companion during pericentric passage. The AGN is also still accreting fast enough to stay in the quasar mode, heating the surrounding gas rather than driving a jet. As the galaxies separate and approach apocentre, at 1370 Myr, we begin to see evidence of a weak jet, a structured outflow directed along the spin axis of the BH ($\hat z$). As the galaxies approach the second pericentric passage, their accretion rates increase due to tidal effects. As the accretion rate of the BH approaches 1~per~cent of the Eddington limit, we see a stronger jet. In the final state of the galaxy, the AGN has reached quiescence. At this time, a weak jet can still be seen. Together, these snapshots illustrate a self-regulating accretion cycle. Tidal interactions between the galaxies drive cold gas to the central regions, increasing AGN activity, which in turn heats and disperses the surrounding gas. This temporarily suppresses fueling until the gas cools and settles, allowing the cycle to repeat.

In Fig. \ref{fig:bhevo}, we show the evolution of the total black hole mass over the first 2.5 Gyr. We also plot a lower bound of the energy reemitted by the BHs into their surroundings. The AGN feedback power is computed as:
\begin{equation}
    P_{BH}=\eta_{\rm feedback} L
\end{equation}
In all of our simulations, we have $\eta_{\rm rad} = 0.1$. $\eta_{\rm feedback}$ is determined by the feedback mode, with $\eta_{\rm feedback}=1$ in the radio mode and $\eta_{\rm feedback}=0.15$ in the quasar mode. In the right panel of the plot, we compute $\dot M$ as $\Delta M_{BH}/\Delta t$, where $\Delta M_{BH}$ is the change in mass of BHs between output steps, and $\Delta t$ is the time between outputs. To provide a lower bound on the feedback power, we take $\eta_{\rm feedback}=0.15$ at all times for all simulations. As seen in Fig. \ref{fig:eddington}, the actual feedback energy injected by the BHs is likely close to an order of magnitude higher between subsequent pericentric passages and during the final inspiral.

In the absence of AGN feedback, the BHs grow unregulated, increasing in mass from $2.6\times 10^7\,M_\odot$ to $2.1\times 10^9\,M_\odot$, a factor of $80$. In the other cases, growth is considerably more modest: the BHs reach $5.9\times 10^7\,M_\odot$ in "SN+AGN" (a factor of $2.3$), $4.4\times 10^7\,M_\odot$ in "Strong SN+AGN" (a factor of $1.7$), and $5.2\times 10^7\,M_\odot$ in "AGN" (a factor of $2.0$). Despite ending with similar final masses, the three AGN feedback simulations have markedly different accretion and feedback histories. As the "AGN" simulation experiences the fastest initial growth of BHs, it injects significantly more feedback energy at early times than either of our simulations with both SN and AGN feedback. The feedback power from the BHs, however, rapidly diminishes. This decrease continues until the first pericentric passage. Although the BHs increase the injection rate of energy by two orders of magnitude following pericentre, this elevated rate is still an order of magnitude lower than the injection rate at early times. Both the "SN+AGN" and "Strong SN + AGN" simulations, which experience weaker AGN feedback at earlier times than the "AGN" simulation, show AGN feedback strength close to an order of magnitude stronger than the "AGN" simulation at first pericentric passage. For these simulations, their AGN feedback powers at first pericentric passage surpass their initial AGN feedback powers. The "Strong SN + AGN", which initially had the weakest AGN feedback of our simulations, undergoes a prolonged burst, allowing its BH mass to approach that of the "SN + AGN" case.

In Fig. \ref{fig:stellarevo}, we show the evolution of the total stellar mass formed over the first 2.5 Gyr of the simulations. We also plot the feedback power injected by the SN. We compute the supernova feedback power as:
\begin{equation}
   P_{SN} = E_{\rm SN} \eta_{\rm SN} \dot M_{\star} 
\end{equation}
where $E_{\rm SN}$ is the energy produced by supernovae, $\eta_{\rm SN}$ is the mass normalized supernova rate, and $\dot M_{\star}$ is the star formation rate. We vary $E_{\rm SN}$ and $\eta_{\rm SN}$, as described in Section \ref{subsec:ic} for our simulations. In the right panel of the plot, we compute $\dot M_\star$ from the birth times and birth masses of star particles in the final snapshot, binned in 10 Myr intervals.

The stellar mass of the galaxies is regulated almost exclusively by SN feedback in these gas-rich high-z systems. Over the course of the merger, SN inject $1.4\times 10^{60}$ erg in "SN+AGN", while our lower bound on the AGN feedback energy is $8.8\times 10^{59}$ erg. Despite AGN feedback injecting energy comparable to that of SN, the final stellar mass formed differs by less than 1~per~cent between simulations with and without AGN feedback ($3.5\times 10^{10}\,M_\odot$ versus $3.4\times 10^{10}\,M_\odot$). By contrast, doubling $E_{\rm SN}$ in "Strong SN+AGN" reduces the final stellar mass by 20~per~cent to $2.7\times 10^{10}\,M_\odot$, and in the absence of SN feedback, star formation proceeds largely unimpeded, reaching $5.5\times 10^{10}\,M_\odot$. 

Most of this stellar mass, however, forms during the initial burst of star formation, before the galaxies interact (80~per~cent in "SN+AGN" and "SN", 90~per~cent in "Strong SN+AGN" and "AGN" form within the first 200 Myr). During this burst, "SN+AGN" and "SN" form nearly identical stellar masses, $\sim2.7\times10^{10}\,M_\odot$, differing by only 0.2~per~cent. Considering only stars formed after 800 Myr, such that we capture the pericentric burst while neglecting the initial transient, "SN+AGN" forms $3.8\times10^{9}\,M_\odot$ compared to $3.6\times10^{9}\,M_\odot$ in "SN", 6~per~cent more with AGN than without. Doubling $E_{\rm SN}$ reduces this to $1.6\times10^{9}\,M_\odot$, a reduction of 60~per~cent. This reduction exceeds what the difference in gas supply alone would produce. At pericentric passage, when most of this star formation occurs, "Strong SN+AGN" has 29~per~cent less cold, dense gas within the central 5 kpc than "SN+AGN". For a Schmidt law with exponent 3/2, as in our star formation model, this deficit predicts a suppression of only $\sim$40~per~cent. The remaining suppression likely reflects the stronger SN feedback acting on the gas that remains, consistent with the longer period of halted star formation following pericentric passage in "Strong SN+AGN". In "AGN", only $1.0\times10^{9}\,M_\odot$ forms after 0.8 Gyr, as most of its gas is consumed during the unregulated initial burst. This confirms that $P_{\rm SN}$, not $P_{\rm BH}$, is primarily responsible for setting stellar mass.

The SN and AGN energies compared above are injected energies. The mechanical SN scheme \citep{Kimm2015MNRAS} accounts for radiative losses below the resolution scale, while thermal AGN energy deposited in dense gas may be partly radiated away, so the fraction of each that couples to the gas may differ. To estimate how much of this energy couples to galactic outflows, we measure the total energy flux (kinetic energy plus enthalpy) of outflowing gas through a shell between 9.5 and 10.5 kpc centred on each BH. The resulting energy loading factor, $\eta_E \equiv \dot E_{\rm out}/\dot E_{\rm inj}$, integrated over the merger, is 0.63 for SN feedback in "SN", but only 0.09 for AGN feedback in "AGN". Performing this same measurement through a shell between 19 and 21 kpc gives $\eta_E = 0.66$ and 0.04 for "SN" and "AGN", respectively, suggesting that the energy carried by SN-driven outflows is less sensitive to the shell radius than that carried by AGN-driven outflows. "SN+AGN" only has 6~per~cent more energy flowing through the 10 kpc shell than "SN." While this does not identify the cause of the weaker coupling, AGN feedback couples a much smaller fraction of its injected energy into galactic outflows, consistent with its relatively weak effect on star formation. 

Through
the 10 kpc shell, we also compute the mass loading factor, $\eta_M \equiv \dot M_{\rm out}/\dot M_\star$. Integrated over the course of the merger, the total mass of outflowing gas crossing the 10 kpc shell in "SN" is 1.7 times the stellar mass formed. As gas in the galactic fountain is counted each time it crosses the shell outwards, we also compute the net mass loading by subtracting the inflowing gas crossing the same shell, which falls to 0.6. In "AGN", the mass loading is only 0.3, with a net mass loading of 0.02. At 20 kpc, $\eta_M$ falls to 1.1 in "SN" and to 0.06 in "AGN". In "SN", the mass of hot outflowing gas is nearly unchanged between 10 and 20 kpc ($\approx 0.8$ times the stellar mass formed at both radii), while that of cold outflowing gas falls by a factor of $\sim 5$, as most of the cold gas lifted beyond 10 kpc by SN-driven outflows falls back before reaching 20 kpc.

In all simulations, following the initial strong burst of star formation, the SFR declines steadily. We observe a burst of star formation during the first pericentric passage, which is accompanied by a decrease in BH accretion, likely driven by SN feedback heating and dispersing the ISM. Following this pericentric passage, the star formation rate in the simulations with SN feedback decreases by roughly three orders of magnitude from its pericentric peak. This decrease is comparable in depth in "SN+AGN" and "SN", while star formation ceases entirely in "Strong SN+AGN". The duration of this period of diminished star formation, during which the SFR remains below $1\,M_\odot\,{\rm yr}^{-1}$, is $\sim 50$ Myr in "SN+AGN", $\sim 100$ Myr in "SN", and $\sim 140$ Myr in "Strong SN+AGN". Star formation recovers more quickly in "SN+AGN" than in "SN."  In contrast, "AGN", which experiences the same merger dynamics without SN feedback, shows no comparable suppression: its star formation falls by only an order of magnitude from its pericentric peak. The post-pericentric suppression is primarily driven by SN feedback rather than by the merger dynamics. As the galaxies separate, $\dot{M}_\star$ recovers to its pre-pericentric value before declining, remaining enhanced relative to the isolated galaxies, as we discuss below.

Following the initial burst, $P_{\rm SN}$ remains comparable between "SN+AGN" and "Strong SN+AGN" through the first pericentric passage and subsequent apocentre, as the lower star formation rate in "Strong SN+AGN" offsets its larger $E_{\rm SN}$. Although "Strong SN+AGN" forms 60~per~cent fewer stars after 0.8 Gyr, each unit of stellar mass injects twice the energy, so the injected SN power remains similar. Between 0.1 and 1.7 Gyr, the total SN energy injected differs by only 10~per~cent. The factor of 1.6 difference in total SN energy ($2.2\times 10^{60}$ erg in "Strong SN+AGN" versus $1.4\times 10^{60}$ erg in "SN+AGN") is therefore set almost entirely by the initial burst, before star formation can respond to the feedback. In terms of $P_{\rm SN}$, the simulations diverge only during the second pericentric passage. The burst of star formation in "Strong SN+AGN" is delayed, consistent with its slower inspiral seen in Fig. \ref{fig:inspiral}, and weaker, with roughly three times less SN energy injected after 1.7 Gyr. Similarly to the first pericentric passage, this difference is not set by gas supply alone. The deficit of cold, dense gas within the central 5 kpc in "Strong SN+AGN" remains $\sim$30~per~cent between 1.7 and 1.9 Gyr, making it unable to account for the reduction in star formation. In all cases, the systems appear to be quenched during the final inspiral, with star formation rates falling significantly below $1M_\odot \rm yr^{-1}$.

\begin{figure}
    \centering
    \includegraphics[width=\linewidth]{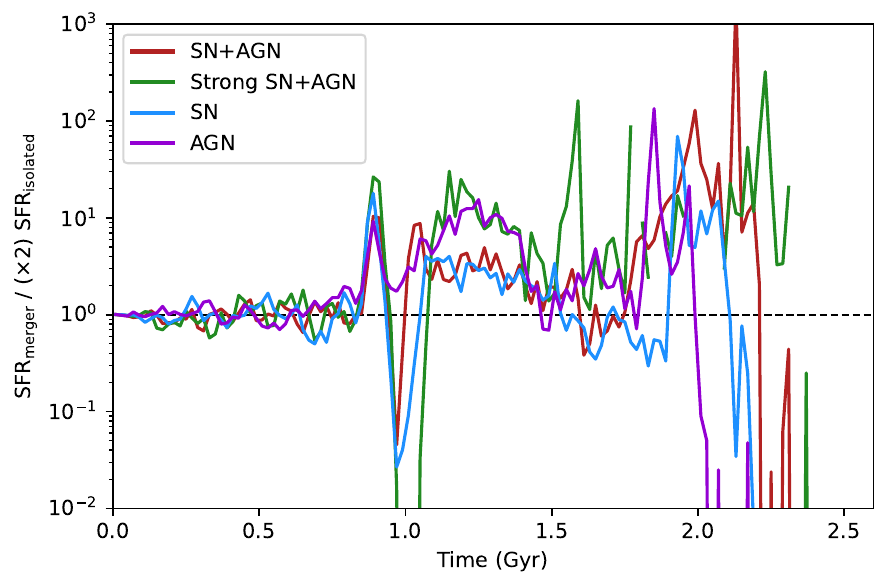}
    \caption{Ratio of the star formation rate in each merger simulation to twice that of the corresponding isolated galaxy, computed from star particle birth times in 20\,Myr bins. Values above unity indicate merger-enhanced star formation and values below unity merger-suppressed star formation. Bins in which the merger forms no stars fall below the plotted range, and the ratio is not shown where the isolated galaxy forms no stars.}
    \label{fig:ratio}
\end{figure}

To separate merger-driven star formation from the secular evolution of the discs, we show in Fig.~\ref{fig:ratio} the ratio of the SFR in each merger to twice that of the corresponding isolated galaxy. Until the galaxies first approach ($\lesssim 0.7$\,Gyr), the ratio fluctuates about unity in all simulations, and the stellar mass formed by this time agrees to within 2~per~cent, so the isolated runs provide a fair control against which to measure the effect of the merger. Because most stars form during the initial burst, the merger increases the total stellar mass formed by only a few per cent. After 0.8 Gyr, however, star formation is dominated by the merger. The mergers form 3--6 times as many stars after this time as the isolated galaxies, such that roughly two thirds to four fifths of these stars are merger-driven.

With SN feedback, about half of this excess forms in the first pericentric burst and about a third in the sustained enhancement that follows. The post-pericentric suppression costs only a few per cent, despite the SFR falling well below the isolated rate for $\sim$100\,Myr. In "AGN", the SFR never falls below that of the isolated galaxies, and the sustained enhancement between pericentric passages provides half of the excess. In total, the merger drives $2.9\times10^9\,M_\odot$ of additional star formation in "SN+AGN" and $2.3\times10^9\,M_\odot$ in "SN", with AGN feedback slightly increasing star formation in the merger and slightly reducing it in the isolated galaxy. We note that differences at this level could arise from stochastic variations between individual runs. Relative to "SN+AGN", doubling $E_{\rm SN}$ reduces the excess to $1.3\times10^9\,M_\odot$ and star formation in the isolated galaxy by a factor of 4, so that about two thirds of the 60~per~cent reduction in star formation after 0.8\,Gyr comes from a weaker response to the merger, and the remainder from stronger regulation of the disc itself.

\subsection{Evolution of Gas Density and Temperature}
\label{subsec:gasphase}
\begin{figure*}
    \centering
    \includegraphics[width=1.0\textwidth]{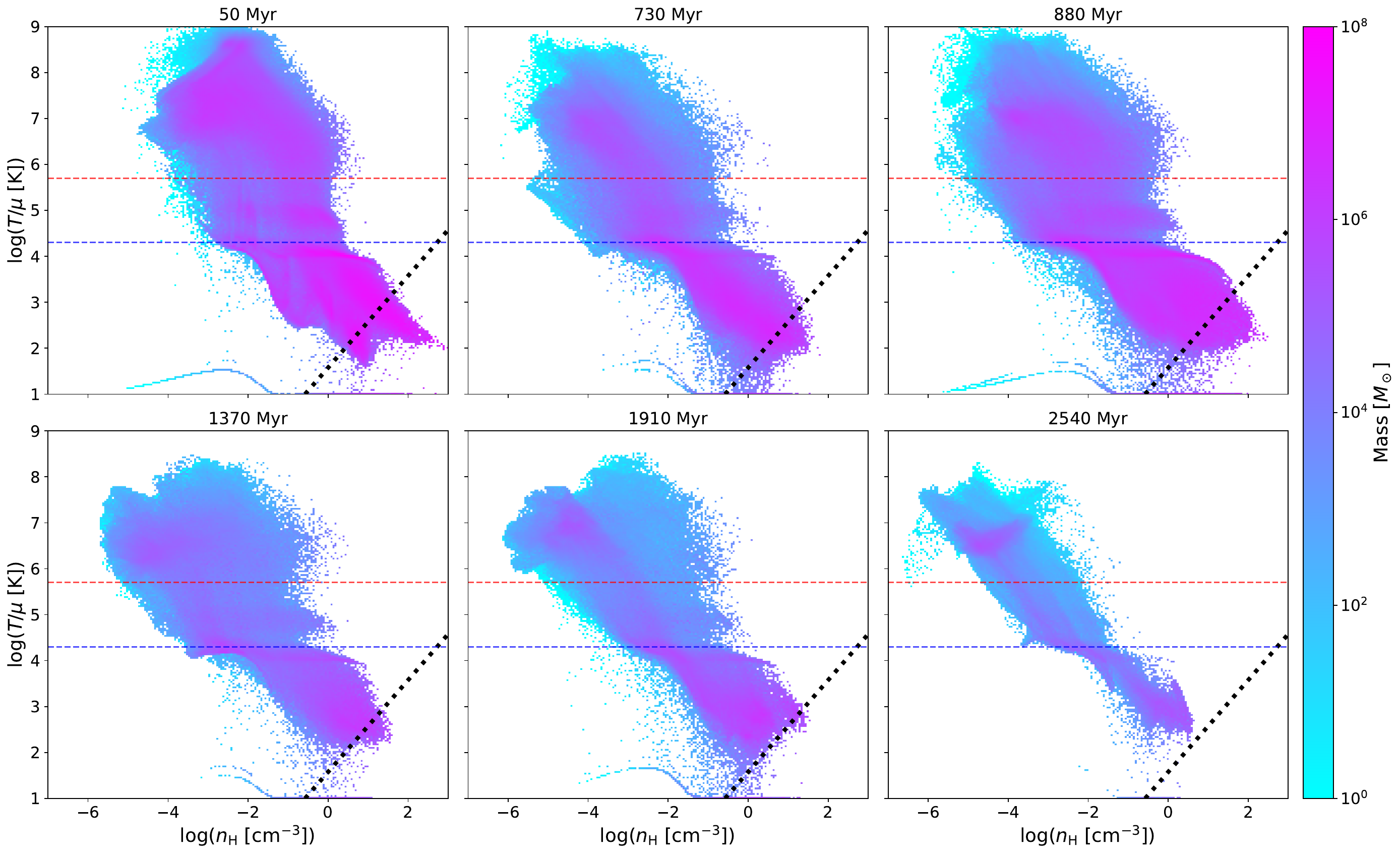}
    \caption{$T$-$n_H$ phase space for the gas in a 20 kpc sphere around one of the BHs from the "SN+AGN" simulation at selected times. The colour bar represents the total gas mass in each bin (200 bins per axis). Dashed horizontal lines at $2\times10^4$K (blue) and $5\times10^5$K (red) indicate boundaries between cold, warm, and hot gas. The dotted black line indicates where the Jeans length, $\lambda_J = c_s/\sqrt{G\rho}$, is equal to the maximum resolution of the AMR grid, $x_{\rm max}$.}
    \label{fig:pdfnvt}
\end{figure*}

\begin{figure*}
    \centering
    \includegraphics[width=1.0\textwidth]{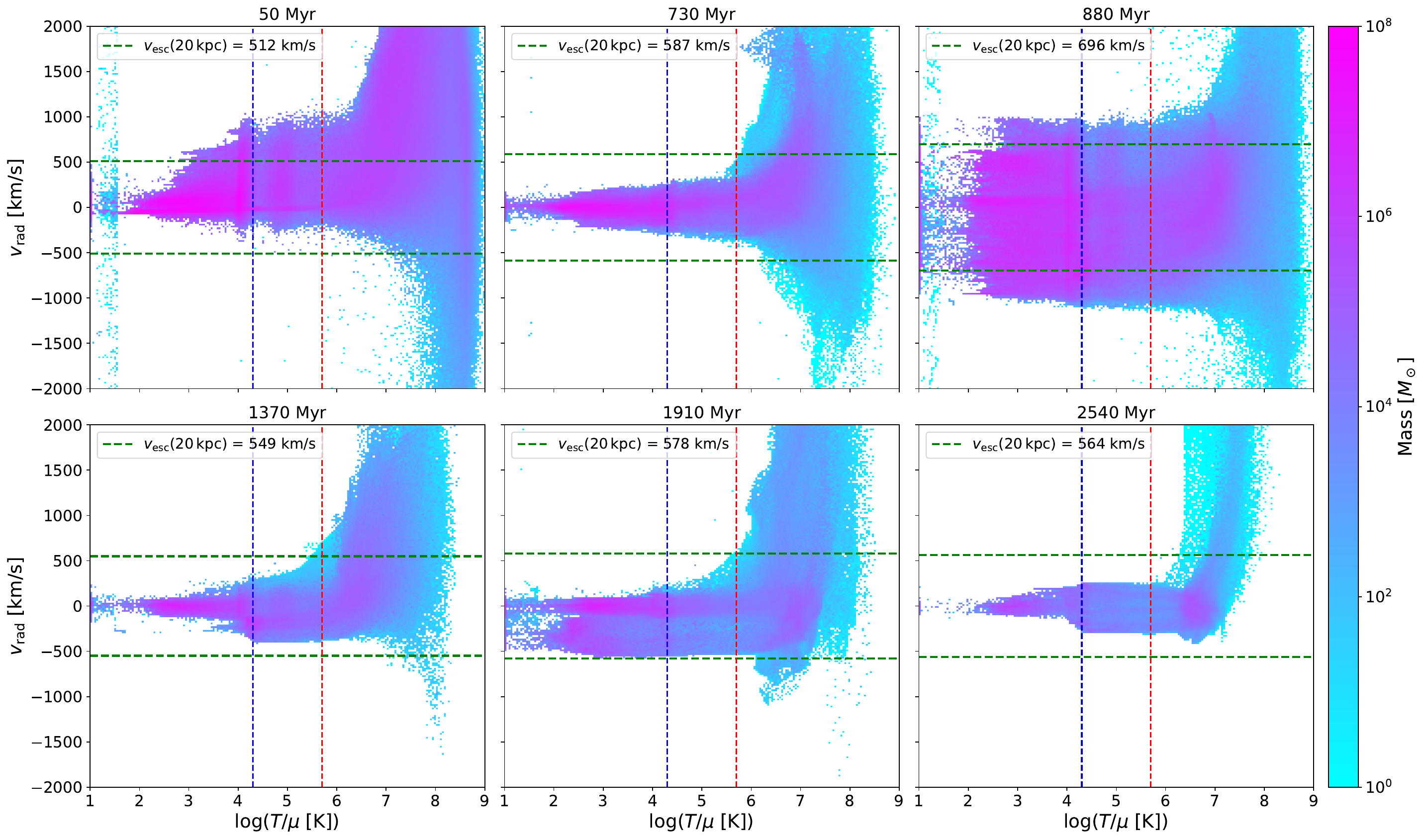}
    \caption{$T-v_{\rm rad}$ phase space for the gas in a 20 kpc sphere around one of the BHs from the "SN+AGN" simulation at selected times. The colour bar represents the total gas mass in each bin (200 bins per axis). Dashed vertical lines at $2\times10^4$K (blue) and $5\times10^5$K (red) indicate boundaries between cold, warm, and hot gas. Dashed horizontal green lines indicate $\pm v_{\rm esc}$, the escape velocity at $R = 20$ kpc computed from Eq.~\ref{eq:phi}, with the value given in each panel.}
    \label{fig:pdftvrv}
\end{figure*}

In Fig. \ref{fig:pdfnvt}, we show mass-weighted, joint probability density functions (PDFs) of $\log_{10}n_H$ and $\log_{10}T$ of the gas in a 20 kpc sphere around one of the BHs in the "SN + AGN" simulation. The output steps used in the histograms are the same as in Fig.\ref{fig:xygas}. Horizontal dashed blue and red lines at $2\times10^4 \rm K$ and $5 \times10^5 \rm K$ separate the cold, warm, and hot ISM. Similarly, in Fig. \ref{fig:pdftvrv} we show the mass-weighted PDFs of $\log_{10}T$ and $v_{\rm rad}$, the radial velocity of gas relative to one of the BHs and measured in its rest frame, for the same output steps. 

In addition to vertical lines separating ISM phases, we also plot dashed green lines at $\pm v_{\rm esc}$, the escape velocity at 20 kpc. We compute $v_{\rm esc} = \sqrt{2|\Phi(R)|}$ at $R = 20$ kpc from the spherically averaged mass profile $M(<r)$ of gas, dark matter, stars, and BHs around the BH, using the standard expression for a spherically symmetric mass distribution,
\begin{equation}
\Phi(R) =-\int_R^{\infty}\frac{GM(<r)}{r^2}{\rm d}r,
\label{eq:phi}
\end{equation}
where the integral is evaluated out to 500 kpc. As the potential is deeper at smaller radii, $v_{\rm esc}(20\,{\rm kpc})$ is the minimum speed required for gas within the sphere to escape, and gas below these lines remains bound to the system.

After the initial burst of star formation, at 50 Myr, the gas is still predominantly both cold and dense, with significant amounts of gas exceeding $n_H$ of 100 per $\rm cm^{-3}$. A large amount of gas is also in the hot phase of the ISM, reaching $10^9 \rm K$ with significant spread in density, with $10^{-5} {\rm cm}^{-3}\lesssim n_H \lesssim 1 {\rm cm}^{-3}$. While the hot ISM is strongly biased towards positive radial velocities at temperatures below $10^8 \rm K$, the hottest gas, exceeding this temperature threshold, exhibits strong inflows and outflows. This extremely hot gas originates from supernovae, which launch gas isotropically, resulting in significant mass flowing both towards and away from the BH. Much of this hot gas exceeds $v_{\rm esc}$, as does some warm and cold gas entrained in the initial outflow.

As the two galaxies approach pericentre, the coldest and densest gas is lost, preferentially consumed by both star formation and black hole accretion. Additionally, the hot, dense gas seen at early times is no longer present, and the hot phase now lies primarily at $T \lesssim 10^8\,{\rm K}$. The hottest gas in the simulation is carried away in supernova-driven outflows while the densest hot gas expands adiabatically, consistent with the ideal gas equation of state imposed on the simulation. At this time, only the hottest gas ($T \gtrsim 10^7 \rm K$) exceeds $v_{\rm esc}$, while the remaining outflowing gas stays below it. At pericentric passage, the gas density increases significantly for all ISM phases. Despite the increase in density, the densest and coldest gas seen at early times is absent. As the 20 kpc sphere now encompasses both galactic centres, the enclosed mass roughly doubles, from $2.5\times 10^{11} \, M_\odot$ to $5.2\times 10^{11} \, M_\odot$, with $v_{\rm esc}$ increasing from 590 km/s to 700 km/s. Gas belonging to the companion galaxy now also enters the sphere, appearing in Fig. \ref{fig:pdftvrv} as cold and warm gas with $|v_{\rm rad}|$ of several hundred km/s. This reflects the relative motion of the two galaxies rather than inflows or outflows.  We again observe the roughly symmetric inflows and outflows of extremely hot supernova-driven gas. While stronger than in the pre-pericentric panel, this feature remains significantly weaker than at early times. Away from pericentric passage, most of the outflowing mass, which is in the cold and warm phases, remains below $v_{\rm esc}$, suggesting that the gas lifted by supernova-driven outflows largely remains bound, eventually falling back as part of a galactic fountain. 

At apocentre, the coldest, densest gas continues to be consumed preferentially by both star formation and accretion. Although the hottest gas in the system is now $\sim 10^8 \rm K$, we continue to observe a weak supernova signature in the radial velocity phase space. When the galaxies are at apocentre, we also see a significant mass of outflowing hot gas, between $10^6 \rm K$ and $10^8 \rm K$, which we attribute to AGN jet feedback. Unlike the cold and warm gas, much of this hot gas exceeds $v_{\rm esc}$. This feature is not seen in the joint PDFs of $\log_{10}T$ and $v_{rad}$ for our simulation without AGN feedback ("SN"). This represents a clear signature of AGN feedback in our simulations. During the period between pericentric passages, SN feedback weakens, and the AGN jet emerges as the dominant driver of hot gas outflows. At this time, the galaxies are isolated, allowing us to compare the phase space at this time to the initial state. The mass of gas and newly formed stars within 20 kpc, which traces the material originating in the gas disc, decreases by 50~per~cent from $2.7\times 10^{10} \, M_\odot$ initially to  $1.4\times 10^{10} \, M_\odot$. By contrast, the collisionless component (dark matter and initial stars) within 20 kpc decreases by only 20~per~cent, from $2.2\times10^{11}\,M_\odot$ to $1.7\times10^{11}\,M_\odot$, providing an upper limit on the effect of tidal interactions. The disc material is redistributed to larger radii much more efficiently than the collisionless component, suggesting that feedback-driven outflows, rather than tidal forces, are primarily responsible for the rearrangement.

As the system approaches its second pericentric passage, the $\log_{10}n_H$ and $\log_{10}T$ phase space shows relatively little change from apocentre, with cold, dense gas continuing to be consumed and hot dense gas continuing to lose mass. At this time, we see minimal gas with large negative radial velocities as star formation slows and supernovae inject less energy into their surroundings. At this time, the outflow is dominated by the hot gas from the AGN jet. In the final state of the system, when star formation has stopped almost entirely, the system appears to be quenched of its cold dense gas. In addition to the mass peak for the remaining cold ISM at $n_H \sim 1 \rm cm^{-3}$ and $T\sim 10^3 \rm K$, representing the circumbinary disc seen in Fig. \ref{fig:xygas}, we observe a second mass peak of hot diffuse gas with $n_H \sim 10^{-5} \rm cm^{-3}$ and $T\sim 10^7 \rm K$. This peak is associated with hot virialized gas in the halo ($T_{\rm vir} \sim (m_pGM)/(2k_BR)$). In the radial velocity phase space, we no longer see any evidence of supernovae, although a weak jet signature persists.  Compared with the combined initial content of both galaxies, the mass of gas and newly formed stars within 20 kpc has decreased by 55~per~cent, from $5.5\times10^{10}\,M_\odot$ to $2.4\times10^{10}\,M_\odot$, and now consists almost entirely of stars, with only $9\times10^{7}\,M_\odot$ of gas remaining. The collisionless component decreases by 40~per~cent, from $4.3\times10^{11}\,M_\odot$ to $2.6\times10^{11}\,M_\odot$. The gap between the two components has narrowed since apocentre as the collisionless component is redistributed during the final merger. The disc material is little changed, however, indicating that most of its redistribution occurred before first apocentre. We note that due to violent relaxation, the density profile of the merged galaxy is well described by an $r^{-2}$ power law (isothermal), consistent with simulations of merger remnants and observations of early-type galaxies \citep{Villumsen1983MNRAS, Zemp2012ApJ, Koopmans2006ApJ}. 

The diagonal dotted line in Fig.~\ref{fig:pdfnvt} marks where the Jeans length equals the grid resolution ($61$ pc). Gas below this line ($\lambda_J < \Delta x_{\rm max}$) is unresolved for gravitational collapse and cooling \citep{Truelove1997ApJ, Teyssier2002A&A}. We note that the temperature of the cold disc gas may be impacted by this resolution limit, as cooling below the Jeans scale is unresolved.

\subsection{Effect of Feedback on Gas Properties}
We now discuss the effect that different feedback mechanisms have on gas properties by comparing PDFs at selected times. We again select gas in a 20 kpc sphere centred around one of the BHs. We use the same output steps as the other sections. We no longer discuss joint PDFs and instead plot $\log_{10}n_H$, $\log_{10}T$, and $v_{\rm rad}$. While at early times the orbital evolution of the systems is fairly similar, as seen in Fig. \ref{fig:inspiral}, the simulations begin to diverge as the system nears apocentre (1370 Myr panel). While the 1370 Myr panel captures each of the galaxies in isolation after pericentric passage and the 2540 Myr panel captures the final state of the system, the 1910 Myr panel captures the galaxies at slightly different phases of the inspiral. As the "SN" simulation is close to its second pericentric passage, all PDFs capture the gas from both discs. Additionally, the "AGN" simulation has progressed beyond its second pericentric passage, and one of the central BHs has been ejected from its gas disc. Both gas discs are captured by the PDFs. For "SN + AGN" and "Strong SN + AGN", we consider the galaxies in isolation.

\begin{figure*}
    \centering
    \includegraphics[width=1.0\textwidth]{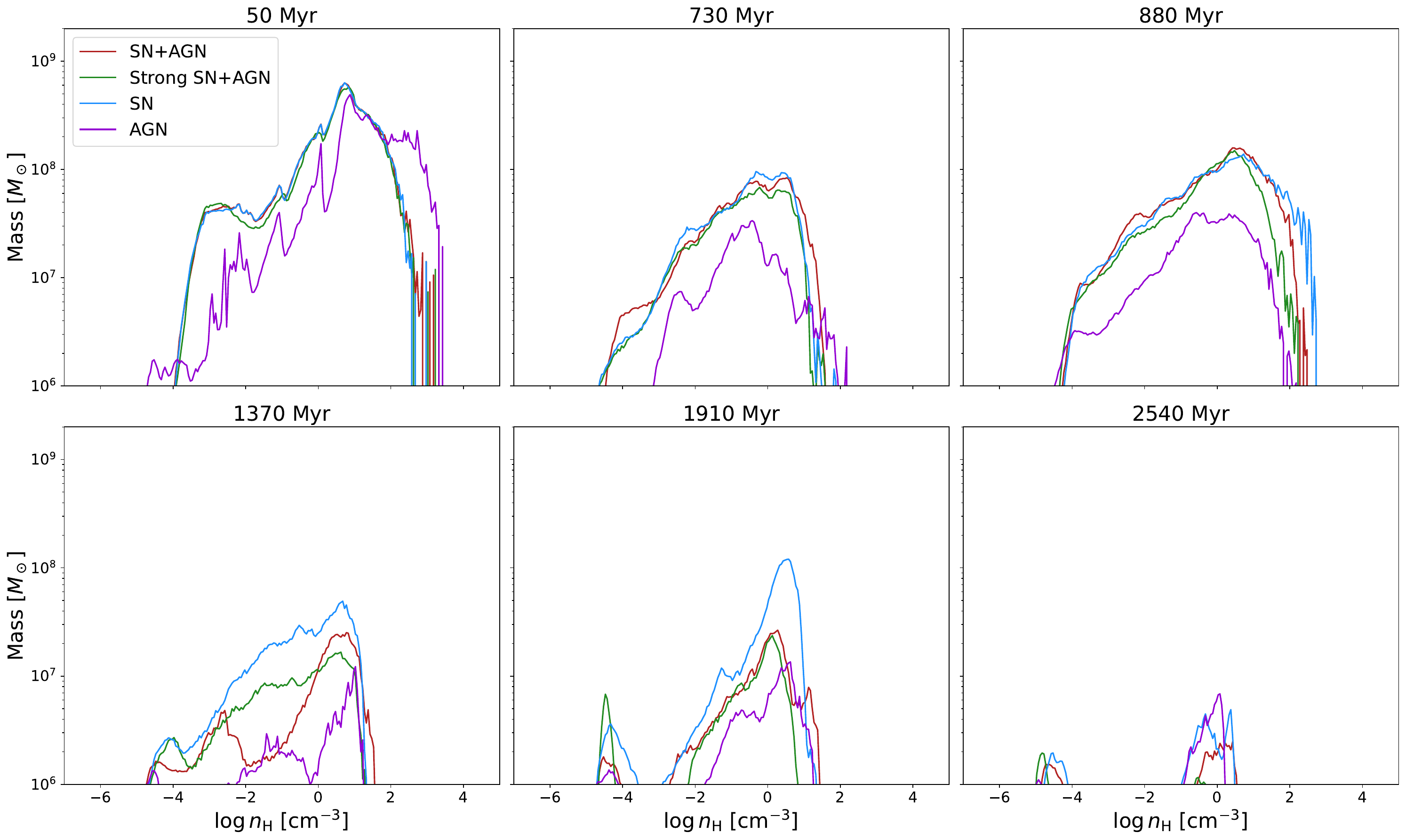}
    \caption{Probability density function of gas density at selected times for different feedback prescriptions.}
    \label{fig:pdfn}
\end{figure*}

In Fig. \ref{fig:pdfn}, we show PDFs of gas density. After 50 Myr of evolution, the gas densities of all simulations are in strong agreement. As AGN feedback injects roughly an order of magnitude less energy than SN feedback during this initial burst, it produces minimal changes in the density PDF. Additionally, $E_{\rm SN}$, the energy per supernova, has no meaningful effect on the PDF. Compared to the other simulations, the "AGN" simulation has an excess of gas mass with $n_H/{\rm cm^{-3}} > 10^2 $ and less gas between $10^{-4} < n_H/{\rm cm^{-3}}< 10 $. In all simulations, star formation occurs preferentially in the densest regions of gas, where supernovae subsequently create underdense bubbles. The absence of these bubbles in the "AGN" simulation likely explains both the excess of dense gas and the deficit of diffuse gas seen in the PDF. As the two galaxies approach pericentre, the simulations with SN feedback remain in strong agreement. The "AGN" simulation has less gas mass at almost all densities as more of its gas is consumed by star formation. This simulation, however, retains a slight excess of mass at $n_H/{\rm cm^{-3}} \gtrsim  10^2$, as star formation and SN feedback deplete the gas in this portion of the PDF in the other simulations. At 880 Myr, when the two galaxies are at pericentre, we see an increase in the normalization of the PDFs for all simulations, accompanied by a shift towards higher densities, consistent with the tidally driven gas inflows and starburst activity characteristic of major mergers \citep{Mihos1996ApJ}. Additionally, while the simulations with SN feedback show few deviations from each other at densities $n_H/{\rm cm^{-3}} < 10 $, they begin to diverge above this cutoff.

The "AGN" PDF also shifts to lower densities, despite having relatively low accretion rates. As the BHs are well below the Eddington limit at this time, this decrease in density is likely related to shock heating from tidal interactions, which heats and disperses the gas to lower densities. At 1370 Myr, the galaxies are approximately at apocentre. In all simulations, the gas has reformed into a compact disc, associated with a peak at $n_H/{\rm cm^{-3}} \approx  10$ in the PDF. Both the "AGN" and "SN + AGN" simulations have a secondary peak at lower densities associated with tidal tails surrounding their compact central discs. Both "Strong SN + AGN" and "SN" have broader density peaks due to the extended and diffuse tidal structures and spiral arms surrounding the galaxy. We observe a weak secondary peak near $n_H/{\rm cm^{-3}} \approx  10^{-4}$ associated with virialized gas in all simulations. The two simulations with both feedback modes now appear to lie between "SN" and "AGN" except at the extremes of the density range of the PDF. As the galaxies approach the second pericentric passage at 1910 Myr, the PDF takes on a bimodal structure. The higher density peak is set by the central disc. Note that while at previous times the disc from the "SN" simulation has been more massive, in this snapshot some of this additional mass comes from the disc of the companion galaxy. While the "AGN" simulation also includes both discs in its PDF, they are largely depleted of gas. In all simulations, we again see a mass peak associated with the gas disc and a secondary peak from the virialized gas. Both features persist through the final states of the simulations. The two simulations with both SN and AGN feedback result in a less massive disc. While the "AGN" simulation produces a relatively massive disc, it also appears to have the least mass in the virialized gas peak.

\begin{figure*}
    \centering
    \includegraphics[width=1.0\textwidth]{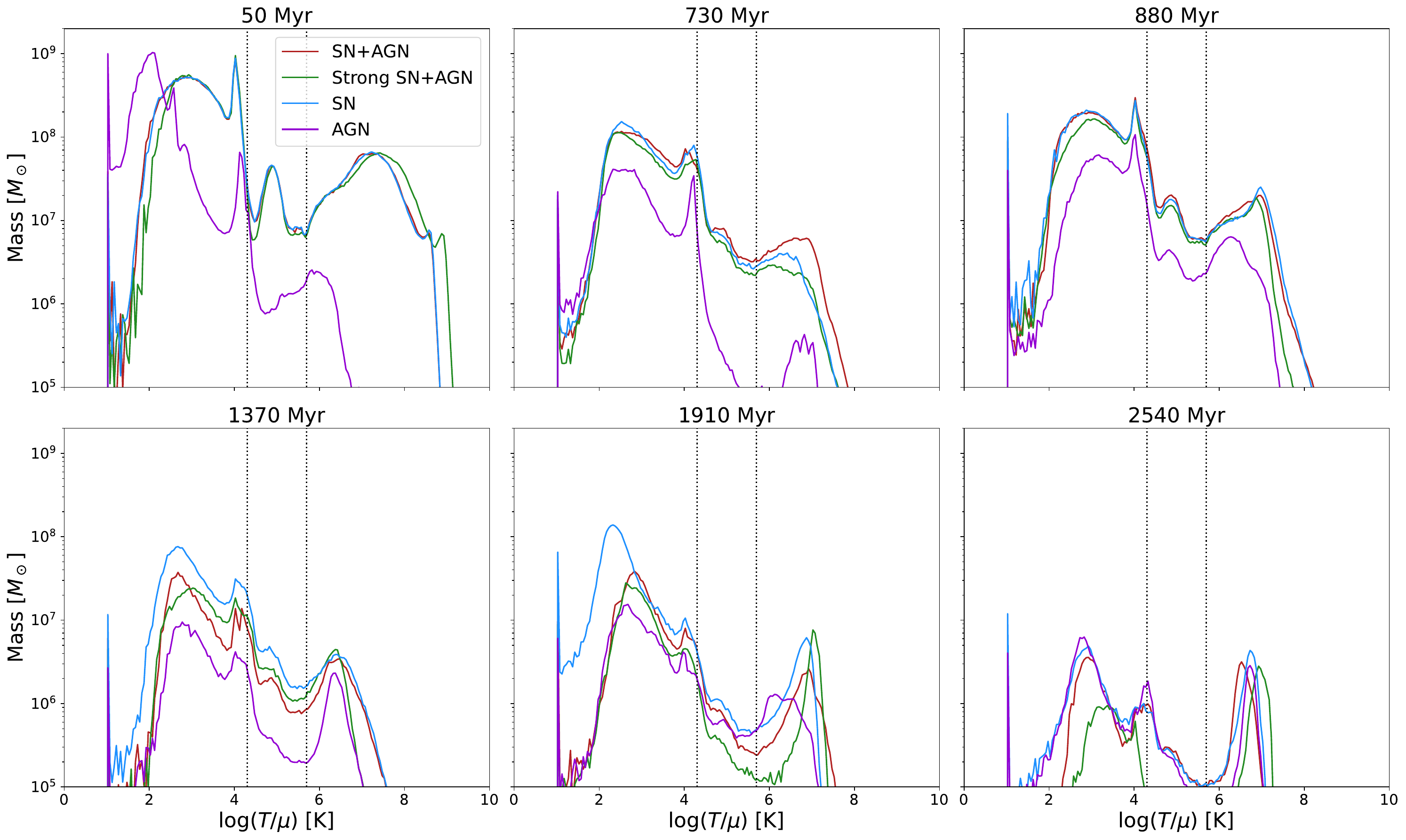}
    \caption{Probability density function of gas temperature at selected times for different feedback prescriptions. Dotted vertical lines at $2\times10^4$K and $5\times10^5$K indicate boundaries between cold, warm, and hot gas.}
    \label{fig:pdft}
\end{figure*}

In Fig. \ref{fig:pdft}, we show PDFs of the gas temperature. We indicate boundaries between the cold, warm, and hot ISM with black dotted lines. In all panels, we see a spike in the PDFs at 10K, the minimum allowed gas temperature. Similarly to the density PDFs, all simulations with SN are in strong agreement, especially in the cold and warm ISM. The mass peak in the hot ISM of the "Strong SN + AGN" simulation occurs at a higher temperature. In the "AGN" simulation, while some gas is heated by AGN feedback, this only affects gas near the centre of the disc, resulting in less mass in the hot ISM and an excess in the cold ISM. As the galaxies approach pericentre, the portion of the PDF representing the cold ISM begins to agree. This agreement in the cold gas distribution persists for the remainder of the simulation with differences in normalization. At this time, we see a mass peak in all simulations at $10^7$K, associated with the virialized halo gas. Despite the differences in feedback mechanisms, the temperature PDFs converge across all simulations at pericentre. This convergence persists for the remainder of the simulation. This suggests that the thermal structure of the ISM during close encounters is set primarily by shock heating from tidal interactions rather than by feedback. This shared thermal structure is not sufficient on its own to suppress star formation. As discussed in Section \ref{subsec:dynamicsandfeedback}, "AGN" shows only a modest decline in star formation after pericentric passage, compared to the strong suppression in the simulations with SN feedback. We again note that the temperature peak at $T \sim 10^2 \rm K$, seen in all simulations, may be impacted by the resolution limits on cooling.

\begin{figure*}
    \centering
    \includegraphics[width=1.0\textwidth]{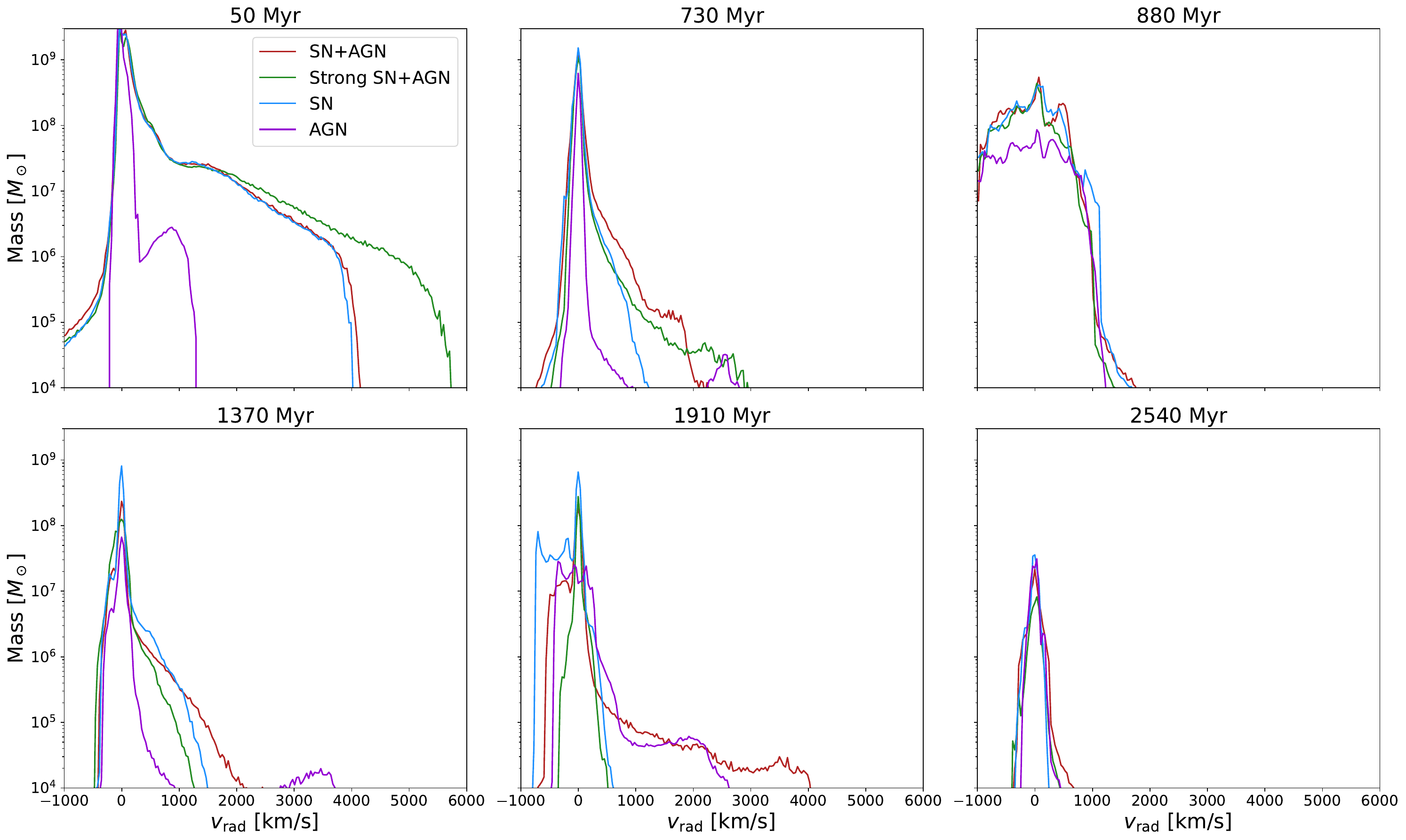}
    \caption{Probability density function of gas radial velocity at selected times for different feedback prescriptions.}
    \label{fig:pdfrv}
\end{figure*}

In Fig. \ref{fig:pdfrv}, we plot PDFs of the radial velocity of gas, relative to one of the BHs. The PDFs are plotted over a radial velocity range between $-1000$ km/s and $6000$ km/s. Although the "SN" PDF shows a peak associated with inflowing gas with $v_{\rm rad} \sim -700$ km/s at 1910 Myr, this peak is likely due to the gas from the approaching companion galaxy rather than feedback-driven inflows, and is therefore excluded from our analysis.
During the initial burst of star formation, the shape of the PDF is set by the strength per supernova. All PDFs with supernovae show an exponential decline with increasing radial velocity for outflowing material above $\sim 2000$ km/s before reaching a steep cutoff. Our simulations with relatively weaker supernovae produce a stronger decline and cutoff at $\sim 4000$ km/s. Doubling the energy per supernova, as is done in "Strong SN + AGN", results in a shallower exponential decline that cuts off at $\sim 6000$ km/s. The supernovae from this initial burst of star formation result in a feature of inflowing gas not seen in the "AGN" simulation. As star formation declines, this signal continues to weaken as the system approaches its first pericentric passage. Additionally, in the "AGN" simulation, rather than seeing an exponential decline in the mass of gas with increasing radial velocity, we observe a mass peak at $v_{\rm rad} \sim 800$ km/s. This feature is produced by weak outflows of gas heated by the AGN while in the quasar mode. At later times, we see mass peaks associated with the jet, of outflowing material with radial velocities in excess of 2000 km/s. 

As the galaxies approach pericentre, accretion slows. We also observe a mass peak of gas at $v_{\rm rad} \sim$ 2500 km/s in the "AGN" simulation. Additionally, the PDFs of outflowing gas in simulations with SN begin to diverge for $v_{\rm rad} \gtrsim$ 1000 km/s. The simulations with both SN and AGN maintain significantly more mass above this threshold than the "SN" simulation. Since the energy injected by supernovae is comparable across all three simulations at this time (to within an order of magnitude), this excess mass is likely associated with AGN jet feedback.
At pericentre, we no longer observe a mass peak associated with the jet in the "AGN" simulation, consistent with the decreased accretion we see at this time. We also observe an increase in inflowing mass in all simulations. Consistent with Section~\ref{subsec:gasphase}, we attribute this to gas from the companion galaxy moving relative to the BH during pericentric passage, rather than to feedback-driven inflows.
At apocentre, we no longer observe meaningful differences in the inflowing gas across our simulations. We also observe the return of the jet in the "AGN" simulation, marked by a mass peak at $v_{\rm rad} \sim$ 3500 km/s.
The PDF of "SN + AGN" returns to having an excess of outflowing gas mass, as compared to "SN." The "Strong SN + AGN" simulation, however, does not meaningfully deviate from "SN," producing marginally weaker outflows with no discernible jet signature. As shown in Fig. \ref{fig:eddington}, the "Strong SN + AGN" simulation undergoes significant fluctuations in accretion rates between pericentric passages, resulting in a weaker jet. Although this variability appears to decrease at late times, the accretion rate also slows significantly, so the jet remains weak. Accordingly, "SN" and "Strong SN + AGN" remain in approximate agreement at all times following the first pericentric passage. As the galaxies approach their second pericentric passage, the "SN + AGN" simulation features a relatively strong jet with some outflowing mass reaching 4000 km/s. This corresponds to the BH accreting just below the 1~per~cent Eddington cutoff of the quasar mode. In the "AGN" simulation, however, the jet has weakened and no longer has significant outflowing mass above 3000 km/s. At 2540 Myr, the galaxies are largely quenched of their gas, and the AGN are largely quiescent. Accordingly, radial velocity is strongly peaked at 0, and we do not observe significant inflows/outflows.

\section{Discussion} \label{sec:discussion}
\subsection{Comparison to Previous Work}
The role of AGN and SN feedback in regulating galactic properties during major mergers has been studied in numerous simulations. Early work by \cite{Springel2005MNRAS} incorporated both multiphase ISM and BH accretion feedback in simulations of gas-rich galaxy mergers, showing that AGN feedback can regulate BH growth and drive quasar winds. \cite{DiMatteo2005Natur} established that the energy released by the quasar during inflows is enough to both quench star formation and inhibit further black hole growth. \cite{Hopkins2006ApJS} then constructed a unified model where merger-driven inflows led to both starbursts and quasar activity. These early models all employed an effective equation of state, which suppresses the multiphase structure of the ISM. In higher-resolution simulations, \cite{Teyssier2010ApJ} showed that when the multiphase ISM was resolved, the dominant driver of star formation is fragmentation into massive dense clouds rather than large-scale inflows. Later, \cite{Hopkins2013MNRAS} improved upon the aforementioned foundational studies using a more realistic model of the ISM, finding that resolved stellar feedback produces sharp drops in star formation between close passages, but that a significant fraction of wind material later falls back onto the discs, such that AGN feedback may be required to explain sharp post-merger cutoffs in star formation. The suppression we observe following the first pericentric passage occurs in all of our simulations with SN feedback, including "SN", consistent with their finding that stellar feedback alone can drive such drops. Unlike their results, however, our SN-only simulation also quenches during the final inspiral without AGN feedback. This difference may reflect differences in feedback implementation and resolution between our simulations and theirs.
\cite{Moreno2021MNRAS} similarly used simulations that resolve the multiphase ISM in mergers of galaxies of unequal sizes to show that close encounters increase the amount of cold dense gas, leading to elevated star formation in the central region. This is again consistent with the cold gas inflows we observe during pericentric passages.

Our findings are generally consistent with previous idealized merger simulations of gas-rich galaxies at high z. Our SFR features peaks during both the first pericentric passage and during the final coalescence. While \cite{Talbot2024MNRAS} find an SFR of $\sim 100 M_\odot {\rm yr}^{-1}$ during the first pericentric passage that is enhanced to $\sim400 M_\odot {\rm yr}^{-1}$ or $\sim700 M_\odot {\rm yr}^{-1}$ during the final coalescence in simulations with and without jets, respectively, in our simulations SFRs are lower during the final coalescence, relative to the pericentric peak. The degree to which the peak during the final inspiral is suppressed, relative to the first pericentric passage, varies by feedback prescription. \cite{Sivasankaran2026MNRAS} similarly found that merger-driven inflows of gas increase SFR by roughly an order of magnitude, in their no-AGN Milky Way mass merger run. However, neither \cite{Sivasankaran2026MNRAS} nor \cite{Talbot2024MNRAS} show the same degree of inter-passage suppression seen in our simulations, which we attribute to the strong regulatory effect of $P_{SN}$ on merger-driven star formation. 
In all of our simulations, the system is quenched during the final inspiral as star formation rates fall below $1 \,M_\odot\rm yr^{-1}$. This is similar to \cite{Sivasankaran2026MNRAS}'s results for barred spiral galaxy (Sbc) mergers, where strong quenching drives SFR to nearly zero post-coalescence. In their Milky Way-like (MW) merger, however, SFR, though suppressed at this phase, continues at a rate comparable to that of an isolated MW galaxy. \cite{Talbot2024MNRAS} find no evidence for rapid quenching, attributing this effect to their jet-only feedback depositing energy preferentially in the halo.

\subsection{Black Hole Growth}

The growth and accretion of BHs are broadly in agreement with \cite{Sivasankaran2026MNRAS}'s results for MW and Sbc, but differ from \cite{Talbot2024MNRAS}. In the absence of AGN feedback, our black holes grow unregulated by nearly two orders of magnitude, demonstrating the necessity of AGN feedback for regulating BH growth. In our simulations with AGN feedback, our BHs grow by a factor of $2-3$, consistent with the 2.0 and 3.3 growth seen in \cite{Sivasankaran2026MNRAS}'s simulations of Sbc and MW mergers, respectively. Our accretion rates are, however, much higher than those observed by \cite{Talbot2024MNRAS} in gas rich systems, where the $\alpha$-disc prescription yields typical accretion rates of $10^{-4} M_\odot {\rm yr}^{-1}$ and peaks of $10^{-1} M_\odot {\rm yr}^{-1}$ during strong inflows. By contrast, the sinks in our simulations with AGN feedback accrete at a few $10^{-3} M_\odot {\rm yr}^{-1}$, corresponding to a $P_{BH} \sim 10^{50} {\rm erg/yr}$ in Fig. \ref{fig:bhevo}, until the systems are quenched of their gas during the final inspiral. \cite{Talbot2024MNRAS} attribute the modest BH growth in their simulations to both the sporadic nature of their $\alpha$-disc accretion prescription, which only allows radially inflowing gas to reach the sub-grid disc, and the fact that black hole spin energy powers the jets, reducing the accreted mass. As our accretion scheme does not reliably capture the GR physics required to evolve black hole spin self-consistently, we do not account for jet angle variability and therefore cannot draw a direct comparison to the jet precession seen in \cite{Talbot2024MNRAS}.

\subsection{Impact of Resolving the Interstellar Medium}

We also contextualize our gas dynamics and phase structure findings against these same studies. We note that differences in sub-grid ISM modelling lead to nuanced distinctions in gas behaviour in the system. \cite{Sivasankaran2026MNRAS} employ the SMUGGLE model within \texttt{AREPO}, which explicitly tracks a multiphase ISM from $10$ K to $10^8$ K with stochastic star formation above $n_{\rm H} = 100$ cm$^{-3}$. \cite{Talbot2024MNRAS}, also using \texttt{AREPO}, instead adopt an effective equation of state with an isothermal $10^4$ K EOS. This avoids overpressurizing the gas but leads to an artificially smooth ISM. These differences are reflected in the cold gas content of outflows. \cite{Talbot2024MNRAS} report significant cold gas mass ($\sim 10^8M_\odot$) in their outflows, which they attribute to a combination of condensation from warmer outflowing material, entrainment of supernova-driven winds, and direct expulsion from the galactic discs. In our simulations, however, the fast outflows that exceed $v_{\rm esc}$ consist almost exclusively of hot, diffuse gas. After the initial burst of star formation, cold gas is lifted only at low radial velocities and remains bound, returning to the galaxy as part of a galactic fountain rather than escaping the system. This suggests that the cold gas content of merger-driven outflows is likely sensitive to ISM modelling assumptions.

The loading factors of our SN-driven outflows ($\eta_E \approx 0.6$ and super-unity $\eta_M$; Section~\ref{subsec:dynamicsandfeedback}) exceed the hot-wind energy loading of 10--20~per~cent found in TIGRESS \citep{Kim2020ApJ} and the sub-unity mass loading of Milky Way-mass and high-redshift massive haloes in FIRE-2 \citep{Pandya2021MNRAS}. This likely reflects our boosted SN energy, as well as differences in where and how outflows are measured. The phase structure of our outflows is consistent with both studies. Most of the cold outflowing mass falls back before reaching 20 kpc, mirroring the fallback of cool outflows in massive galaxies found by \citet{Kim2020ApJ}. At 20 kpc, most of the outflowing mass is hot, as in the massive haloes of \citet{Pandya2021MNRAS}.

Similarly, \cite{Sivasankaran2026MNRAS} find that fast outflows ($v > 3v_{\rm vir}$) are dominated by hot, diffuse gas, with only a small cold gas fraction ($\sim$0.1~per~cent) appearing during final coalescence. Consistent with the previously discussed star formation history, our simulations agree with those of \cite{Sivasankaran2026MNRAS} that AGN feedback becomes most visibly dominant during the quiescent periods between pericentric passages and after final coalescence, when star formation declines. They attribute this to the weakening of stellar feedback and a lowered energy barrier for AGN-driven winds to propagate. Additionally, the quasi-spherical shocks seen in \cite{Talbot2024MNRAS} during pericentric passage may explain the convergence of our temperature PDFs across feedback models at first passage. This suggests that tidal interactions and gravitational torques produce a thermal structure that is largely independent of feedback implementation. Small differences still appear, however, due to dynamical differences across the systems that arise from the feedback effects on stellar and AGN evolution.

The BH accretion variability we see results from the BH sampling the multiphase ISM surrounding it. \cite{Sunseri2026MNRAS} found analogous behaviour in simulations of a massive galaxy at Cosmic Dawn where SMBHs alternate between feast and starvation modes as they sample cold-dense and hot-diffuse regions of gas. The accretion rates of the BHs we simulate fluctuate by factors of several to ten on timescales of 10s of Myr. These are much longer-scale variations than the day to $10^5$~yr variability seen by observers \citep{Schawinski2015MNRAS, Caplar2017ApJ}, which is primarily driven by accretion disc instabilities rather than the fluctuations in the gas supply to which our simulations are sensitive. Characterizing the interplay between the multiphase ISM and BH accretion variability provides a physically motivated means of calibrating the duty cycles of BHs in population models.

\subsection{Observable Spectral Features}
After the burst of star formation during the first pericentric passage, all simulations with SN feedback undergo a period of greatly diminished star formation, lasting $\sim 50$ Myr in "SN + AGN", $\sim 100$ Myr in "SN", and $\sim 140$ Myr in "Strong SN + AGN." During this period, the SFR falls well below that of isolated galaxies with the same feedback. This would produce an observable spectral signature in the integrated light from the merging system. As short-lived O and B stars die out, the ionizing photon flux produced by these stars would drop significantly, which in turn would cause emission lines associated with star formation ($H\alpha$, $H\beta$, $[O\,II]$) to weaken. At this time, the stellar continuum would be dominated by A- and F-type stars, resulting in a strong $H\delta$ absorption feature. This combination of strong Balmer absorption and weak emission is a typical spectroscopic signature of post-starburst (K+A or E+A) galaxies \citep{Quintero2004ApJ, DEugenio2020ApJ}. The depth and duration of this post-starburst signature would vary across our feedback prescriptions. The more effective quenching in the "Strong SN + AGN" simulation produces a more pronounced suppression of emission line flux. 
\cite{Yesuf2014ApJ} observed that AGN activity in post-starburst galaxies peaks $\sim200 \pm100$ Myr after starburst. This sequence is consistent with the period of enhanced AGN activity and diminished star formation following the starburst during the first pericentric passage. Additionally, they conclude that AGN do not cause the initial quenching of starbursts. This too is supported by our simulation, as star formation peaks while the BHs are relatively inactive and wouldn't provide significant energy to regulate the environment.
As star formation falls below 1 $M_\odot {\rm yr}^{-1}$ during the system's final inspiral, the system would exhibit the spectral morphology of a passively evolving early-type galaxy. Observations of the system, in all simulations regardless of feedback prescription, at this time would be consistent with the observed post-starburst to quiescent evolution of both local E+A galaxies \citep{Yang2008ApJ} and massive quiescent systems at comparable redshifts \citep{DEugenio2020ApJ}.
We note that because our galaxies are not replenished by cosmological gas accretion, the degree of quenching may be overestimated relative to galaxies embedded in a cosmological environment. Nevertheless, the isolated galaxies continue to form stars at a low rate after the merger remnants have quenched, albeit only intermittently in "Strong SN+AGN", so the final shutdown of star formation is driven by the merger rather than by gas exhaustion alone.

\section{Conclusions} \label{sec:conclusions}
In this paper, we presented a suite of simulations of idealized major mergers of two gas-rich, Milky Way-sized galaxies using the adaptive mesh refinement code \textsc{ramses}. These simulations explore the effects of different feedback prescriptions (AGN feedback alone, SN feedback alone, and both in combination) on the orbital dynamics, black hole and stellar mass evolution, and gas properties of the system. We follow the system from an initial parabolic orbit to its final coalescence, modelling black hole accretion via a Bondi-Hoyle-Lyttleton scheme and AGN feedback through both quasar and jet modes. We examined the impacts of AGN and SN feedback on star formation, black hole growth, and the multiphase structure of the ISM during the merger.

Our main findings are summarized below:
\begin{itemize}

    \item In these gas-rich, high-z environments, star formation is regulated primarily by SN feedback. Despite AGN feedback injecting energy comparable to that of SN over the course of the merger (a lower bound of $8.8\times10^{59}$ erg versus $1.4\times10^{60}$ erg in the "SN+AGN" simulation), the final stellar mass formed differs by less than 1~per~cent between simulations with and without AGN feedback ($3.45\times10^{10}\,M_\odot$ versus $3.42\times10^{10}\,M_\odot$). Doubling the SN energy in the "Strong SN+AGN" simulation reduces the final stellar mass by 20~per~cent to $2.7\times10^{10}\,M_\odot$. Most stars (80--90~per~cent) form during the initial burst before the galaxies interact, but after 0.8\,Gyr the mergers form 3--6 times as many stars as isolated galaxies with the same feedback. Over this period, the stellar mass formed is 6~per~cent higher with AGN than without, while doubling the SN energy reduces it by 60~per~cent, about two thirds of which reflects a weaker response to the merger.
    
    \item The dynamics of the inspiral are primarily set by the total stellar mass of the merging system, which determines the strength of dynamical friction. In our simulation without SN feedback where star formation is largely unregulated, the inspiral occurs fastest. Conversely, our simulation with stronger SN produces the least stellar mass, causing it to have the slowest inspiral. 

    \item The Eddington ratio fluctuates by factors of 3 to 12 about its 25 Myr rolling average. Simulations with both SN and AGN feedback saw greater variability than the combined variability of simulations with either feedback mechanism in isolation. The power spectral density follows ${\rm PSD} \propto \omega^{-1}$ for all feedback prescriptions, which is much shallower than the $\omega^{-2}$ expected from supersonic turbulence. 

    \item When regulated by AGN feedback, our black holes grow modestly over the course of the merger, from $2.6\times 10^7\,M_\odot$ to $4.4$--$5.9\times 10^7\,M_\odot$ (a factor of $ 1.7$--$2.3$). In the absence of AGN feedback, they grow unregulated to $2.1\times 10^9\,M_\odot$, an increase of nearly two orders of magnitude (a factor of $80$).

    \item All simulations are quenched during the final inspiral, with star formation rates falling below $1 \,M_\odot \rm yr^{-1}$. This quenching is likely aided by the absence of cosmological gas accretion in our idealized merger simulations. We also find significant suppression of star formation immediately following the system's first pericentric passage. The duration ($50-150$ Myr) of this quiescent period would produce a post-starburst (K+A or E+A) spectral signature detectable in integrated light as strong Balmer absorption with weak emission lines, consistent with observed E+A galaxies. This period is longest in the simulation with the strongest SN feedback, and its depth is comparable with and without AGN feedback. 

    \item AGN jet feedback drives collimated outflows of hot ($10^6 -10^8$ K) gas. Much of this hot gas exceeds the escape velocity. After the initial burst of star formation, cold gas is lifted only at low radial velocities and remains bound, returning to the galaxy as part of a galactic fountain.

    \item During the final coalescence, the system exhibits a bimodal gas distribution consisting of a cold, dense circumbinary disc and a hot, diffuse virialized halo component. This state is reached in all simulations, though the relative masses of these components vary by feedback prescription.
    
\end{itemize}

Our results leave room for future work. Our maximum resolution of 61 pc limits our ability to resolve the cold phase of the ISM. At higher resolutions, the adaptive mesh may capture cold-dense substructures entrained in the outflowing gas that lie below the refinement level of our simulations. Additionally, higher-resolution simulations would allow for more reliable measurements of BH spin evolution. The large torques exerted by gas in our simulations produce large and unrealistic changes in both the magnitude and direction of the BH spin. Addressing these limitations would allow for more detailed studies of jet launching and propagation in future work.   

\section*{Acknowledgements}
We thank Nick Choustikov for developing the early version of the AGN feedback routine in \textsc{ramses}. The simulations in this article were performed using computational resources managed and supported by Princeton University’s Research Computing. This material is based upon work supported by the National Science Foundation (NSF) and the
U.S.-Israel Binational Science Foundation (BSF) under Award Number 2406558 and Award Title ``The Origin of the Excess of Bright Galaxies at Cosmic Dawn''.

\section*{Data Availability}

 The data used in the simulations from this article will be shared upon reasonable request to the corresponding author.



\bibliographystyle{mnras}
\bibliography{agn_feedback_mergers} 

@ARTICLE{Kim2016ApJ,
       author = {{Kim}, Ji-hoon and {Agertz}, Oscar and {Teyssier}, Romain and {Butler}, Michael J. and {Ceverino}, Daniel and {Choi}, Jun-Hwan and {Feldmann}, Robert and {Keller}, Ben W. and {Lupi}, Alessandro and {Quinn}, Thomas and {Revaz}, Yves and {Wallace}, Spencer and {Gnedin}, Nickolay Y. and {Leitner}, Samuel N. and {Shen}, Sijing and {Smith}, Britton D. and {Thompson}, Robert and {Turk}, Matthew J. and {Abel}, Tom and {Arraki}, Kenza S. and {Benincasa}, Samantha M. and {Chakrabarti}, Sukanya and {DeGraf}, Colin and {Dekel}, Avishai and {Goldbaum}, Nathan J. and {Hopkins}, Philip F. and {Hummels}, Cameron B. and {Klypin}, Anatoly and {Li}, Hui and {Madau}, Piero and {Mandelker}, Nir and {Mayer}, Lucio and {Nagamine}, Kentaro and {Nickerson}, Sarah and {O'Shea}, Brian W. and {Primack}, Joel R. and {Roca-F{\`a}brega}, Santi and {Semenov}, Vadim and {Shimizu}, Ikkoh and {Simpson}, Christine M. and {Todoroki}, Keita and {Wadsley}, James W. and {Wise}, John H. and {AGORA Collaboration}},
        title = "{The AGORA High-resolution Galaxy Simulations Comparison Project. II. Isolated Disk Test}",
      journal = {\apj},
         year = 2016,
        month = dec,
       volume = {833},
       number = {2},
          eid = {202},
        pages = {202},
          doi = {10.3847/1538-4357/833/2/202},
archivePrefix = {arXiv},
       eprint = {1610.03066},
 primaryClass = {astro-ph.GA},
       adsurl = {https://ui.adsabs.harvard.edu/abs/2016ApJ...833..202K}
}

@ARTICLE{Villumsen1983MNRAS,
       author = {{Villumsen}, J.~V.},
        title = "{Simulations of galaxy mergers. II}",
      journal = {\mnras},
         year = 1983,
        month = jul,
       volume = {204},
        pages = {219-236},
          doi = {10.1093/mnras/204.1.219},
       adsurl = {https://ui.adsabs.harvard.edu/abs/1983MNRAS.204..219V}
}

@ARTICLE{Zemp2012ApJ,
       author = {{Zemp}, Marcel and {Gnedin}, Oleg Y. and {Gnedin}, Nickolay Y. and {Kravtsov}, Andrey V.},
        title = "{The Impact of Baryon Physics on the Structure of High-redshift Galaxies}",
      journal = {\apj},
         year = 2012,
        month = mar,
       volume = {748},
       number = {1},
          eid = {54},
        pages = {54},
          doi = {10.1088/0004-637X/748/1/54},
archivePrefix = {arXiv},
       eprint = {1108.5384},
 primaryClass = {astro-ph.GA},
       adsurl = {https://ui.adsabs.harvard.edu/abs/2012ApJ...748...54Z}
}

@ARTICLE{Koopmans2006ApJ,
       author = {{Koopmans}, L{\'e}on V.~E. and {Treu}, Tommaso and {Bolton}, Adam S. and {Burles}, Scott and {Moustakas}, Leonidas A.},
        title = "{The Sloan Lens ACS Survey. III. The Structure and Formation of Early-Type Galaxies and Their Evolution since z \raisebox{-0.5ex}\textasciitilde 1}",
      journal = {\apj},
         year = 2006,
        month = oct,
       volume = {649},
       number = {2},
        pages = {599-615},
          doi = {10.1086/505696},
archivePrefix = {arXiv},
       eprint = {astro-ph/0601628},
 primaryClass = {astro-ph},
       adsurl = {https://ui.adsabs.harvard.edu/abs/2006ApJ...649..599K}
}

@ARTICLE{Sivasankaran2026MNRAS,
       author = {{Sivasankaran}, Aneesh and {Blecha}, Laura and {Torrey}, Paul and {Kelley}, Luke Zoltan and {Bhowmick}, Aklant and {Vogelsberger}, Mark and {Hernquist}, Lars and {Marinacci}, Federico and {Sales}, Laura V.},
        title = "{AGN feedback in merging galaxies with a SMUGGLE multiphase ISM}",
      journal = {\mnras},
         year = 2026,
        month = jan,
       volume = {545},
       number = {3},
          eid = {staf2044},
        pages = {staf2044},
          doi = {10.1093/mnras/staf2044},
archivePrefix = {arXiv},
       eprint = {2511.13024},
 primaryClass = {astro-ph.GA},
       adsurl = {https://ui.adsabs.harvard.edu/abs/2026MNRAS.545f2044S}
}

@ARTICLE{Talbot2024MNRAS,
       author = {{Talbot}, Rosie Y. and {Sijacki}, Debora and {Bourne}, Martin A.},
        title = "{Simulations of spin-driven AGN jets in gas-rich galaxy mergers}",
      journal = {\mnras},
         year = 2024,
        month = mar,
       volume = {528},
       number = {3},
        pages = {5432-5451},
          doi = {10.1093/mnras/stae392},
archivePrefix = {arXiv},
       eprint = {2306.07316},
 primaryClass = {astro-ph.GA},
       adsurl = {https://ui.adsabs.harvard.edu/abs/2024MNRAS.528.5432T}
}

@ARTICLE{Truelove1997ApJ,
       author = {{Truelove}, J. Kelly and {Klein}, Richard I. and {McKee}, Christopher F. and {Holliman}, II, John H. and {Howell}, Louis H. and {Greenough}, Jeffrey A.},
        title = "{The Jeans Condition: A New Constraint on Spatial Resolution in Simulations of Isothermal Self-gravitational Hydrodynamics}",
      journal = {\apjl},
         year = 1997,
        month = nov,
       volume = {489},
       number = {2},
        pages = {L179-L183},
          doi = {10.1086/310975},
       adsurl = {https://ui.adsabs.harvard.edu/abs/1997ApJ...489L.179T}
}

@ARTICLE{Teyssier2002A&A,
       author = {{Teyssier}, R.},
        title = "{Cosmological hydrodynamics with adaptive mesh refinement. A new high resolution code called RAMSES}",
      journal = {\aap},
         year = 2002,
        month = apr,
       volume = {385},
        pages = {337-364},
          doi = {10.1051/0004-6361:20011817},
archivePrefix = {arXiv},
       eprint = {astro-ph/0111367},
 primaryClass = {astro-ph},
       adsurl = {https://ui.adsabs.harvard.edu/abs/2002A&A...385..337T}
}

@ARTICLE{Mihos1996ApJ,
       author = {{Mihos}, J. Christopher and {Hernquist}, Lars},
        title = "{Gasdynamics and Starbursts in Major Mergers}",
      journal = {\apj},
         year = 1996,
        month = jun,
       volume = {464},
        pages = {641},
          doi = {10.1086/177353},
archivePrefix = {arXiv},
       eprint = {astro-ph/9512099},
 primaryClass = {astro-ph},
       adsurl = {https://ui.adsabs.harvard.edu/abs/1996ApJ...464..641M}
}

@article{BondiHoyleMNRAS1944,
    author = {Bondi, H. and Hoyle, F.},
    title = {On the Mechanism of Accretion by Stars},
    journal = {Monthly Notices of the Royal Astronomical Society},
    volume = {104},
    number = {5},
    pages = {273-282},
    year = {1944},
    month = {10},
    issn = {0035-8711},
    doi = {10.1093/mnras/104.5.273},
    url = {https://doi.org/10.1093/mnras/104.5.273},
    eprint = {https://academic.oup.com/mnras/article-pdf/104/5/273/8072203/mnras104-0273.pdf},
}

@article{BondiMNRAS1952,
    author = {Bondi, H.},
    title = {On Spherically Symmetrical Accretion},
    journal = {Monthly Notices of the Royal Astronomical Society},
    volume = {112},
    number = {2},
    pages = {195-204},
    year = {1952},
    month = {04},
    issn = {0035-8711},
    doi = {10.1093/mnras/112.2.195},
    url = {https://doi.org/10.1093/mnras/112.2.195},
    eprint = {https://academic.oup.com/mnras/article-pdf/112/2/195/9073555/mnras112-0195.pdf},
}

@article{HoyleLyttleton1939, 
title={The effect of interstellar matter on climatic variation}, 
volume={35}, 
DOI={10.1017/S0305004100021150}, 
number={3}, journal={Mathematical Proceedings of the Cambridge Philosophical Society}, 
author={Hoyle, F. and Lyttleton, R. A.}, 
year={1939}, 
pages={405–415}}

@article{KrumholzAPJ2004,
doi = {10.1086/421935},
url = {https://doi.org/10.1086/421935},
year = {2004},
month = {aug},
publisher = {},
volume = {611},
number = {1},
pages = {399},
author = {Krumholz, Mark R. and McKee, Christopher F. and Klein, Richard I.},
title = {Embedding Lagrangian Sink Particles in Eulerian Grids},
journal = {The Astrophysical Journal}
}

@article{BeckmannMNRAS2018,
    author = {Beckmann, R S and Slyz, A and Devriendt, J},
    title = {Bondi or not Bondi: the impact of resolution on accretion and drag force modelling for supermassive black holes},
    journal = {Monthly Notices of the Royal Astronomical Society},
    volume = {478},
    number = {1},
    pages = {995-1016},
    year = {2018},
    month = {04},
    issn = {0035-8711},
    doi = {10.1093/mnras/sty931},
    url = {https://doi.org/10.1093/mnras/sty931},
    eprint = {https://academic.oup.com/mnras/article-pdf/478/1/995/25023337/sty931.pdf},
}

@BOOK{HockneyEastwood1981,
       author = {{Hockney}, R.~W. and {Eastwood}, J.~W.},
        title = "{Computer Simulation Using Particles}",
         year = 1981,
    publisher = {CRC Press},
       address = {New York},
       adsurl = {https://ui.adsabs.harvard.edu/abs/1981csup.book.....H}
}

@ARTICLE{Schmidt1ApJ1959,
       author = {{Schmidt}, Maarten},
        title = "{The Rate of Star Formation.}",
      journal = {\apj},
         year = 1959,
        month = mar,
       volume = {129},
        pages = {243},
          doi = {10.1086/146614},
       adsurl = {https://ui.adsabs.harvard.edu/abs/1959ApJ...129..243S}
}

@ARTICLE{KennicuttARA&A1998,
       author = {{Kennicutt}, Jr., Robert C.},
        title = "{Star Formation in Galaxies Along the Hubble Sequence}",
      journal = {\araa},
         year = 1998,
        month = jan,
       volume = {36},
        pages = {189-232},
          doi = {10.1146/annurev.astro.36.1.189},
archivePrefix = {arXiv},
       eprint = {astro-ph/9807187},
 primaryClass = {astro-ph},
       adsurl = {https://ui.adsabs.harvard.edu/abs/1998ARA&A..36..189K}
}

@ARTICLE{RaseraA&A2006,
       author = {{Rasera}, Y. and {Teyssier}, R.},
        title = "{The history of the baryon budget. Cosmic logistics in a hierarchical universe}",
      journal = {\aap},
         year = 2006,
        month = jan,
       volume = {445},
       number = {1},
        pages = {1-27},
          doi = {10.1051/0004-6361:20053116},
archivePrefix = {arXiv},
       eprint = {astro-ph/0505473},
 primaryClass = {astro-ph},
       adsurl = {https://ui.adsabs.harvard.edu/abs/2006A&A...445....1R}
}

@ARTICLE{Ferland1998PASP,
       author = {{Ferland}, G.~J. and {Korista}, K.~T. and {Verner}, D.~A. and {Ferguson}, J.~W. and {Kingdon}, J.~B. and {Verner}, E.~M.},
        title = "{CLOUDY 90: Numerical Simulation of Plasmas and Their Spectra}",
      journal = {\pasp},
         year = 1998,
        month = jul,
       volume = {110},
       number = {749},
        pages = {761-778},
          doi = {10.1086/316190},
       adsurl = {https://ui.adsabs.harvard.edu/abs/1998PASP..110..761F}
}

@article{Courty2004A&A,
	author = {Courty, S. and Alimi, J. M.},
	title = {Thermodynamic evolution of cosmological baryonic gas - I. Influence of non-equipartition processes},
	DOI= "10.1051/0004-6361:20031736",
	url= "https://doi.org/10.1051/0004-6361:20031736",
	journal = {A&A},
	year = 2004,
	volume = 416,
	number = 3,
	pages = "875-888",
}

@ARTICLE{Maccarone2003A&A,
       author = {{Maccarone}, T.~J.},
        title = "{Do X-ray binary spectral state transition luminosities vary?}",
      journal = {\aap},
         year = 2003,
        month = oct,
       volume = {409},
        pages = {697-706},
          doi = {10.1051/0004-6361:20031146},
archivePrefix = {arXiv},
       eprint = {astro-ph/0308036},
 primaryClass = {astro-ph},
       adsurl = {https://ui.adsabs.harvard.edu/abs/2003A&A...409..697M}
}

@ARTICLE{Quintero2004ApJ,
       author = {{Quintero}, Alejandro D. and {Hogg}, David W. and {Blanton}, Michael R. and {Schlegel}, David J. and {Eisenstein}, Daniel J. and {Gunn}, James E. and {Brinkmann}, J. and {Fukugita}, Masataka and {Glazebrook}, Karl and {Goto}, Tomotsugu},
        title = "{Selection and Photometric Properties of K+A Galaxies}",
      journal = {\apj},
         year = 2004,
        month = feb,
       volume = {602},
       number = {1},
        pages = {190-199},
          doi = {10.1086/380601},
archivePrefix = {arXiv},
       eprint = {astro-ph/0307074},
 primaryClass = {astro-ph},
       adsurl = {https://ui.adsabs.harvard.edu/abs/2004ApJ...602..190Q}
}

@ARTICLE{DEugenio2020ApJ,
       author = {{D'Eugenio}, C. and {Daddi}, E. and {Gobat}, R. and {Strazzullo}, V. and {Lustig}, P. and {Delvecchio}, I. and {Jin}, S. and {Puglisi}, A. and {Calabr{\'o}}, A. and {Mancini}, C. and {Dickinson}, M. and {Cimatti}, A. and {Onodera}, M.},
        title = "{The Typical Massive Quiescent Galaxy at z {\ensuremath{\sim}} 3 is a Post-starburst}",
      journal = {\apjl},
         year = 2020,
        month = mar,
       volume = {892},
       number = {1},
          eid = {L2},
        pages = {L2},
          doi = {10.3847/2041-8213/ab7a96},
archivePrefix = {arXiv},
       eprint = {2003.04342},
 primaryClass = {astro-ph.GA},
       adsurl = {https://ui.adsabs.harvard.edu/abs/2020ApJ...892L...2D}
}

@ARTICLE{Yang2008ApJ,
       author = {{Yang}, Yujin and {Zabludoff}, Ann I. and {Zaritsky}, Dennis and {Mihos}, J. Christopher},
        title = "{The Detailed Evolution of E+A Galaxies into Early Types}",
      journal = {\apj},
         year = 2008,
        month = dec,
       volume = {688},
       number = {2},
        pages = {945-971},
          doi = {10.1086/591656},
archivePrefix = {arXiv},
       eprint = {0801.1190},
 primaryClass = {astro-ph},
       adsurl = {https://ui.adsabs.harvard.edu/abs/2008ApJ...688..945Y}
}

@ARTICLE{Yesuf2014ApJ,
       author = {{Yesuf}, Hassen M. and {Faber}, S.~M. and {Trump}, Jonathan R. and {Koo}, David C. and {Fang}, Jerome J. and {Liu}, F.~S. and {Wild}, Vivienne and {Hayward}, Christopher C.},
        title = "{From Starburst to Quiescence: Testing Active Galactic Nucleus feedback in Rapidly Quenching Post-starburst Galaxies}",
      journal = {\apj},
         year = 2014,
        month = sep,
       volume = {792},
       number = {2},
          eid = {84},
        pages = {84},
          doi = {10.1088/0004-637X/792/2/84},
archivePrefix = {arXiv},
       eprint = {1407.3834},
 primaryClass = {astro-ph.GA},
       adsurl = {https://ui.adsabs.harvard.edu/abs/2014ApJ...792...84Y}
}

@ARTICLE{Kimm2015MNRAS,
       author = {{Kimm}, Taysun and {Cen}, Renyue and {Devriendt}, Julien and {Dubois}, Yohan and {Slyz}, Adrianne},
        title = "{Towards simulating star formation in turbulent high-z galaxies with mechanical supernova feedback}",
      journal = {\mnras},
         year = 2015,
        month = aug,
       volume = {451},
       number = {3},
        pages = {2900-2921},
          doi = {10.1093/mnras/stv1211},
archivePrefix = {arXiv},
       eprint = {1501.05655},
 primaryClass = {astro-ph.GA},
       adsurl = {https://ui.adsabs.harvard.edu/abs/2015MNRAS.451.2900K}
}

@ARTICLE{Dubois2012MNRAS,
       author = {{Dubois}, Yohan and {Devriendt}, Julien and {Slyz}, Adrianne and {Teyssier}, Romain},
        title = "{Self-regulated growth of supermassive black holes by a dual jet-heating active galactic nucleus feedback mechanism: methods, tests and implications for cosmological simulations}",
      journal = {\mnras},
         year = 2012,
        month = mar,
       volume = {420},
       number = {3},
        pages = {2662-2683},
          doi = {10.1111/j.1365-2966.2011.20236.x},
archivePrefix = {arXiv},
       eprint = {1108.0110},
 primaryClass = {astro-ph.CO},
       adsurl = {https://ui.adsabs.harvard.edu/abs/2012MNRAS.420.2662D}
}

@ARTICLE{Li2025A&A,
       author = {{Li}, Kunyang and {Volonteri}, Marta and {Dubois}, Yohan and {Beckmann}, Ricarda and {Trebitsch}, Maxime},
        title = "{RAMCOAL: Tracking on-the-fly massive black hole binary evolution and coalescence in galaxy simulations}",
      journal = {\aap},
         year = 2025,
        month = sep,
       volume = {701},
          eid = {A232},
        pages = {A232},
          doi = {10.1051/0004-6361/202452562},
archivePrefix = {arXiv},
       eprint = {2410.07856},
 primaryClass = {astro-ph.GA},
       adsurl = {https://ui.adsabs.harvard.edu/abs/2025A&A...701A.232L}
}

@ARTICLE{Springel2005MNRAS,
       author = {{Springel}, Volker and {Di Matteo}, Tiziana and {Hernquist}, Lars},
        title = "{Modelling feedback from stars and black holes in galaxy mergers}",
      journal = {\mnras},
         year = 2005,
        month = aug,
       volume = {361},
       number = {3},
        pages = {776-794},
          doi = {10.1111/j.1365-2966.2005.09238.x},
archivePrefix = {arXiv},
       eprint = {astro-ph/0411108},
 primaryClass = {astro-ph},
       adsurl = {https://ui.adsabs.harvard.edu/abs/2005MNRAS.361..776S}
}

@ARTICLE{DiMatteo2005Natur,
       author = {{Di Matteo}, Tiziana and {Springel}, Volker and {Hernquist}, Lars},
        title = "{Energy input from quasars regulates the growth and activity of black holes and their host galaxies}",
      journal = {\nat},
         year = 2005,
        month = feb,
       volume = {433},
       number = {7026},
        pages = {604-607},
          doi = {10.1038/nature03335},
archivePrefix = {arXiv},
       eprint = {astro-ph/0502199},
 primaryClass = {astro-ph},
       adsurl = {https://ui.adsabs.harvard.edu/abs/2005Natur.433..604D}
}

@ARTICLE{Hopkins2006ApJS,
       author = {{Hopkins}, Philip F. and {Hernquist}, Lars and {Cox}, Thomas J. and {Di Matteo}, Tiziana and {Robertson}, Brant and {Springel}, Volker},
        title = "{A Unified, Merger-driven Model of the Origin of Starbursts, Quasars, the Cosmic X-Ray Background, Supermassive Black Holes, and Galaxy Spheroids}",
      journal = {\apjs},
         year = 2006,
        month = mar,
       volume = {163},
       number = {1},
        pages = {1-49},
          doi = {10.1086/499298},
archivePrefix = {arXiv},
       eprint = {astro-ph/0506398},
 primaryClass = {astro-ph},
       adsurl = {https://ui.adsabs.harvard.edu/abs/2006ApJS..163....1H}
}

@ARTICLE{Hopkins2013MNRAS,
       author = {{Hopkins}, Philip F. and {Cox}, Thomas J. and {Hernquist}, Lars and {Narayanan}, Desika and {Hayward}, Christopher C. and {Murray}, Norman},
        title = "{Star formation in galaxy mergers with realistic models of stellar feedback and the interstellar medium}",
      journal = {\mnras},
         year = 2013,
        month = apr,
       volume = {430},
       number = {3},
        pages = {1901-1927},
          doi = {10.1093/mnras/stt017},
archivePrefix = {arXiv},
       eprint = {1206.0011},
 primaryClass = {astro-ph.CO},
       adsurl = {https://ui.adsabs.harvard.edu/abs/2013MNRAS.430.1901H}
}

@ARTICLE{Moreno2021MNRAS,
       author = {{Moreno}, Jorge and {Torrey}, Paul and {Ellison}, Sara L. and {Patton}, David R. and {Bottrell}, Connor and {Bluck}, Asa F.~L. and {Hani}, Maan H. and {Hayward}, Christopher C. and {Bullock}, James S. and {Hopkins}, Philip F. and {Hernquist}, Lars},
        title = "{Spatially resolved star formation and fuelling in galaxy interactions}",
      journal = {\mnras},
         year = 2021,
        month = may,
       volume = {503},
       number = {3},
        pages = {3113-3133},
          doi = {10.1093/mnras/staa2952},
archivePrefix = {arXiv},
       eprint = {2009.11289},
 primaryClass = {astro-ph.GA},
       adsurl = {https://ui.adsabs.harvard.edu/abs/2021MNRAS.503.3113M}
}

@ARTICLE{Teyssier2010ApJ,
       author = {{Teyssier}, Romain and {Chapon}, Damien and {Bournaud}, Fr{\'e}d{\'e}ric},
        title = "{The Driving Mechanism of Starbursts in Galaxy Mergers}",
      journal = {\apjl},
         year = 2010,
        month = sep,
       volume = {720},
       number = {2},
        pages = {L149-L154},
          doi = {10.1088/2041-8205/720/2/L149},
archivePrefix = {arXiv},
       eprint = {1006.4757},
 primaryClass = {astro-ph.CO},
       adsurl = {https://ui.adsabs.harvard.edu/abs/2010ApJ...720L.149T}
}

@ARTICLE{Andalman2025MNRAS,
       author = {{Andalman}, Zachary L. and {Teyssier}, Romain and {Dekel}, Avishai},
        title = "{On the origin of the high star formation efficiency in massive galaxies at Cosmic Dawn}",
      journal = {\mnras},
         year = 2025,
        month = jul,
       volume = {540},
       number = {4},
        pages = {3350-3383},
          doi = {10.1093/mnras/staf930},
archivePrefix = {arXiv},
       eprint = {2410.20530},
 primaryClass = {astro-ph.GA},
       adsurl = {https://ui.adsabs.harvard.edu/abs/2025MNRAS.540.3350A}
}

@ARTICLE{Sunseri2026MNRAS,
       author = {{Sunseri}, James and {Andalman}, Zachary L. and {Teyssier}, Romain},
        title = "{Supermassive black hole growth in massive galaxies at Cosmic Dawn}",
      journal = {\mnras},
         year = 2026,
        month = jul,
       volume = {550},
       number = {1},
          eid = {stag1129},
        pages = {stag1129},
          doi = {10.1093/mnras/stag1129},
archivePrefix = {arXiv},
       eprint = {2510.19822},
 primaryClass = {astro-ph.GA},
       adsurl = {https://ui.adsabs.harvard.edu/abs/2026MNRAS.550g1129S}
}

@ARTICLE{Caplar2017ApJ,
       author = {{Caplar}, Neven and {Lilly}, Simon J. and {Trakhtenbrot}, Benny},
        title = "{Optical Variability of AGNs in the PTF/iPTF Survey}",
      journal = {\apj},
         year = 2017,
        month = jan,
       volume = {834},
       number = {2},
          eid = {111},
        pages = {111},
          doi = {10.3847/1538-4357/834/2/111},
archivePrefix = {arXiv},
       eprint = {1611.03082},
 primaryClass = {astro-ph.GA},
       adsurl = {https://ui.adsabs.harvard.edu/abs/2017ApJ...834..111C}
}

@ARTICLE{Schawinski2015MNRAS,
       author = {{Schawinski}, Kevin and {Koss}, Michael and {Berney}, Simon and {Sartori}, Lia F.},
        title = "{Active galactic nuclei flicker: an observational estimate of the duration of black hole growth phases of {\ensuremath{\sim}}{}10$^{5}$ yr}",
      journal = {\mnras},
         year = 2015,
        month = aug,
       volume = {451},
       number = {3},
        pages = {2517-2523},
          doi = {10.1093/mnras/stv1136},
archivePrefix = {arXiv},
       eprint = {1505.06733},
 primaryClass = {astro-ph.GA},
       adsurl = {https://ui.adsabs.harvard.edu/abs/2015MNRAS.451.2517S}
}

@ARTICLE{White1978MNRAS,
       author = {{White}, S.~D.~M. and {Rees}, M.~J.},
        title = "{Core condensation in heavy halos: a two-stage theory for galaxy formation and clustering.}",
      journal = {\mnras},
         year = 1978,
        month = may,
       volume = {183},
        pages = {341-358},
          doi = {10.1093/mnras/183.3.341},
       adsurl = {https://ui.adsabs.harvard.edu/abs/1978MNRAS.183..341W}
}

@ARTICLE{Madau2014ARA&A,
       author = {{Madau}, Piero and {Dickinson}, Mark},
        title = "{Cosmic Star-Formation History}",
      journal = {\araa},
         year = 2014,
        month = aug,
       volume = {52},
        pages = {415-486},
          doi = {10.1146/annurev-astro-081811-125615},
archivePrefix = {arXiv},
       eprint = {1403.0007},
 primaryClass = {astro-ph.CO},
       adsurl = {https://ui.adsabs.harvard.edu/abs/2014ARA&A..52..415M}
}

@ARTICLE{Hopkins2007ApJ,
       author = {{Hopkins}, Philip F. and {Richards}, Gordon T. and {Hernquist}, Lars},
        title = "{An Observational Determination of the Bolometric Quasar Luminosity Function}",
      journal = {\apj},
         year = 2007,
        month = jan,
       volume = {654},
       number = {2},
        pages = {731-753},
          doi = {10.1086/509629},
archivePrefix = {arXiv},
       eprint = {astro-ph/0605678},
 primaryClass = {astro-ph},
       adsurl = {https://ui.adsabs.harvard.edu/abs/2007ApJ...654..731H}
}

@ARTICLE{Amaro-Seoane2017arXiv,
       author = {{Amaro-Seoane}, Pau and {Audley}, Heather and {Babak}, Stanislav and {Baker}, John and {Barausse}, Enrico and {Bender}, Peter and {Berti}, Emanuele and {Binetruy}, Pierre and {Born}, Michael and {Bortoluzzi}, Daniele and {Camp}, Jordan and {Caprini}, Chiara and {Cardoso}, Vitor and {Colpi}, Monica and {Conklin}, John and {Cornish}, Neil and {Cutler}, Curt and {Danzmann}, Karsten and {Dolesi}, Rita and {Ferraioli}, Luigi and {Ferroni}, Valerio and {Fitzsimons}, Ewan and {Gair}, Jonathan and {Gesa Bote}, Lluis and {Giardini}, Domenico and {Gibert}, Ferran and {Grimani}, Catia and {Halloin}, Hubert and {Heinzel}, Gerhard and {Hertog}, Thomas and {Hewitson}, Martin and {Holley-Bockelmann}, Kelly and {Hollington}, Daniel and {Hueller}, Mauro and {Inchauspe}, Henri and {Jetzer}, Philippe and {Karnesis}, Nikos and {Killow}, Christian and {Klein}, Antoine and {Klipstein}, Bill and {Korsakova}, Natalia and {Larson}, Shane L and {Livas}, Jeffrey and {Lloro}, Ivan and {Man}, Nary and {Mance}, Davor and {Martino}, Joseph and {Mateos}, Ignacio and {McKenzie}, Kirk and {McWilliams}, Sean T and {Miller}, Cole and {Mueller}, Guido and {Nardini}, Germano and {Nelemans}, Gijs and {Nofrarias}, Miquel and {Petiteau}, Antoine and {Pivato}, Paolo and {Plagnol}, Eric and {Porter}, Ed and {Reiche}, Jens and {Robertson}, David and {Robertson}, Norna and {Rossi}, Elena and {Russano}, Giuliana and {Schutz}, Bernard and {Sesana}, Alberto and {Shoemaker}, David and {Slutsky}, Jacob and {Sopuerta}, Carlos F. and {Sumner}, Tim and {Tamanini}, Nicola and {Thorpe}, Ira and {Troebs}, Michael and {Vallisneri}, Michele and {Vecchio}, Alberto and {Vetrugno}, Daniele and {Vitale}, Stefano and {Volonteri}, Marta and {Wanner}, Gudrun and {Ward}, Harry and {Wass}, Peter and {Weber}, William and {Ziemer}, John and {Zweifel}, Peter},
        title = "{Laser Interferometer Space Antenna}",
      journal = {arXiv e-prints},
         year = 2017,
        month = feb,
          eid = {arXiv:1702.00786},
        pages = {arXiv:1702.00786},
          doi = {10.48550/arXiv.1702.00786},
archivePrefix = {arXiv},
       eprint = {1702.00786},
 primaryClass = {astro-ph.IM},
       adsurl = {https://ui.adsabs.harvard.edu/abs/2017arXiv170200786A}
}

@ARTICLE{Kormendy2013ARA&A,
       author = {{Kormendy}, John and {Ho}, Luis C.},
        title = "{Coevolution (Or Not) of Supermassive Black Holes and Host Galaxies}",
      journal = {\araa},
         year = 2013,
        month = aug,
       volume = {51},
       number = {1},
        pages = {511-653},
          doi = {10.1146/annurev-astro-082708-101811},
archivePrefix = {arXiv},
       eprint = {1304.7762},
 primaryClass = {astro-ph.CO},
       adsurl = {https://ui.adsabs.harvard.edu/abs/2013ARA&A..51..511K}
}

@ARTICLE{Toomre1972ApJ,
       author = {{Toomre}, Alar and {Toomre}, Juri},
        title = "{Galactic Bridges and Tails}",
      journal = {\apj},
         year = 1972,
        month = dec,
       volume = {178},
        pages = {623-666},
          doi = {10.1086/151823},
       adsurl = {https://ui.adsabs.harvard.edu/abs/1972ApJ...178..623T}
}

@ARTICLE{Churazov2005MNRAS,
       author = {{Churazov}, E. and {Sazonov}, S. and {Sunyaev}, R. and {Forman}, W. and {Jones}, C. and {B{\"o}hringer}, H.},
        title = "{Supermassive black holes in elliptical galaxies: switching from very bright to very dim}",
      journal = {\mnras},
         year = 2005,
        month = oct,
       volume = {363},
       number = {1},
        pages = {L91-L95},
          doi = {10.1111/j.1745-3933.2005.00093.x},
archivePrefix = {arXiv},
       eprint = {astro-ph/0507073},
 primaryClass = {astro-ph},
       adsurl = {https://ui.adsabs.harvard.edu/abs/2005MNRAS.363L..91C}
}

@ARTICLE{Merloni2008MNRAS,
       author = {{Merloni}, Andrea and {Heinz}, Sebastian},
        title = "{A synthesis model for AGN evolution: supermassive black holes growth and feedback modes}",
      journal = {\mnras},
         year = 2008,
        month = aug,
       volume = {388},
       number = {3},
        pages = {1011-1030},
          doi = {10.1111/j.1365-2966.2008.13472.x},
archivePrefix = {arXiv},
       eprint = {0805.2499},
 primaryClass = {astro-ph},
       adsurl = {https://ui.adsabs.harvard.edu/abs/2008MNRAS.388.1011M}
}

@ARTICLE{Rosdahl2018MNRAS,
       author = {{Rosdahl}, Joakim and {Katz}, Harley and {Blaizot}, J{\'e}r{\'e}my and {Kimm}, Taysun and {Michel-Dansac}, L{\'e}o and {Garel}, Thibault and {Haehnelt}, Martin and {Ocvirk}, Pierre and {Teyssier}, Romain},
        title = "{The SPHINX cosmological simulations of the first billion years: the impact of binary stars on reionization}",
      journal = {\mnras},
         year = 2018,
        month = sep,
       volume = {479},
       number = {1},
        pages = {994-1016},
          doi = {10.1093/mnras/sty1655},
archivePrefix = {arXiv},
       eprint = {1801.07259},
 primaryClass = {astro-ph.GA},
       adsurl = {https://scixplorer.org/abs/2018MNRAS.479..994R}
}

@ARTICLE{Dekel2009Natur,
       author = {{Dekel}, A. and {Birnboim}, Y. and {Engel}, G. and {Freundlich}, J. and {Goerdt}, T. and {Mumcuoglu}, M. and {Neistein}, E. and {Pichon}, C. and {Teyssier}, R. and {Zinger}, E.},
        title = "{Cold streams in early massive hot haloes as the main mode of galaxy formation}",
      journal = {\nat},
         year = 2009,
        month = jan,
       volume = {457},
       number = {7228},
        pages = {451-454},
          doi = {10.1038/nature07648},
archivePrefix = {arXiv},
       eprint = {0808.0553},
 primaryClass = {astro-ph},
       adsurl = {https://scixplorer.org/abs/2009Natur.457..451D}
}

@ARTICLE{Speagle2014ApJS,
       author = {{Speagle}, J.~S. and {Steinhardt}, C.~L. and {Capak}, P.~L. and {Silverman}, J.~D.},
        title = "{A Highly Consistent Framework for the Evolution of the Star-Forming ``Main Sequence'' from z \raisebox{-0.5ex}\textasciitilde 0-6}",
      journal = {\apjs},
         year = 2014,
        month = oct,
       volume = {214},
       number = {2},
          eid = {15},
        pages = {15},
          doi = {10.1088/0067-0049/214/2/15},
archivePrefix = {arXiv},
       eprint = {1405.2041},
 primaryClass = {astro-ph.GA},
       adsurl = {https://scixplorer.org/abs/2014ApJS..214...15S}
}

@ARTICLE{Sanders2015ApJ,
       author = {{Sanders}, Ryan L. and {Shapley}, Alice E. and {Kriek}, Mariska and {Reddy}, Naveen A. and {Freeman}, William R. and {Coil}, Alison L. and {Siana}, Brian and {Mobasher}, Bahram and {Shivaei}, Irene and {Price}, Sedona H. and et al.},
        title = "{The MOSDEF Survey: Mass, Metallicity, and Star-formation Rate at z \raisebox{-0.5ex}\textasciitilde 2.3}",
      journal = {\apj},
         year = 2015,
        month = feb,
       volume = {799},
       number = {2},
          eid = {138},
        pages = {138},
          doi = {10.1088/0004-637X/799/2/138},
archivePrefix = {arXiv},
       eprint = {1408.2521},
 primaryClass = {astro-ph.GA},
       adsurl = {https://scixplorer.org/abs/2015ApJ...799..138S}
}

@ARTICLE{Kim2020ApJ,
       author = {{Kim}, Chang-Goo and {Ostriker}, Eve C. and {Somerville}, Rachel S. and {Bryan}, Greg L. and {Fielding}, Drummond B. and {Forbes}, John C. and {Hayward}, Christopher C. and {Hernquist}, Lars and {Pandya}, Viraj},
        title = "{First Results from SMAUG: Characterization of Multiphase Galactic Outflows from a Suite of Local Star-forming Galactic Disk Simulations}",
      journal = {\apj},
         year = 2020,
        month = sep,
       volume = {900},
       number = {1},
          eid = {61},
        pages = {61},
          doi = {10.3847/1538-4357/aba962},
archivePrefix = {arXiv},
       eprint = {2006.16315},
 primaryClass = {astro-ph.GA},
       adsurl = {https://scixplorer.org/abs/2020ApJ...900...61K}
}

@ARTICLE{Pandya2021MNRAS,
       author = {{Pandya}, Viraj and {Fielding}, Drummond B. and {Angl{\'e}s-Alc{\'a}zar}, Daniel and {Somerville}, Rachel S. and {Bryan}, Greg L. and {Hayward}, Christopher C. and {Stern}, Jonathan and {Kim}, Chang-Goo and {Quataert}, Eliot and {Forbes}, John C. and et al.},
        title = "{Characterizing mass, momentum, energy, and metal outflow rates of multiphase galactic winds in the FIRE-2 cosmological simulations}",
      journal = {\mnras},
         year = 2021,
        month = dec,
       volume = {508},
       number = {2},
        pages = {2979-3008},
          doi = {10.1093/mnras/stab2714},
archivePrefix = {arXiv},
       eprint = {2103.06891},
 primaryClass = {astro-ph.GA},
       adsurl = {https://scixplorer.org/abs/2021MNRAS.508.2979P}
}





\bsp	
\label{lastpage}
\end{document}